\documentclass{aa}

\usepackage{graphicx}
\usepackage{txfonts}
\usepackage{placeins}   % \FloatBarrier
\usepackage{amsmath}
\usepackage{multirow}
\usepackage{captcont}    % continued captions across float pages

\begin{document}
\nolinenumbers

   \title{Wide ultracool companions to white dwarfs in Euclid DR1}

   \author{Jianxing Chen\inst{1,2}\corrauth{jxchen@bnu.edu.cn}
        \and Hao Tian\inst{3,1}
        \and Jianning Fu\inst{1,2,4}\corrauth{jnfu@bnu.edu.cn}
        }

   \institute{Institute for Frontiers in Astronomy and Astrophysics, Beijing Normal University, Beijing 102206, P. R. China
   \and
   School of Physics and Astronomy, Beijing Normal University,
              Beijing 100875, P. R. China
        \and National Astronomical Observatories, Chinese Academy of Sciences, Beijing 100101, P. R. China
        \and Xinjiang Astronomical Observatory, Chinese Academy of Sciences, Urumqi 830011, Xinjiang, P. R. China}

   \date{Received --; accepted --}

  \abstract
   {Wide ultracool companions to white dwarfs provide independent age and
    distance constraints for objects near and below the hydrogen-burning
    limit, but resolved systems remain scarce. Euclid DR1-Foundation
    combines infrared depth, angular resolution, and spectroscopy,
    extending the accessible companion luminosities and host distances.}
   {We aim to identify resolved wide ultracool companions to Gaia white
    dwarfs in Euclid DR1, test their physical associations, and
    characterise the search sensitivity and spectroscopic systems.}
   {We searched around 15,192 unique Gaia white dwarfs for resolved
    neighbours at projected separations of up to 3000~au, yielding 560
    candidate pair records. We used Euclid, VHS, and CatWISE2020
    astrometry, NISP-S template fitting, and forward simulations to test
    associations, classify candidates, and estimate membership scores and
    selection efficiencies. White-dwarf age models and coeval evolutionary
    tracks provided host ages and companion properties.}
   {Nine systems are astrometrically associated with their white-dwarf
    hosts: six new ultracool companions, two published benchmarks, and an
    M6 companion; seven have strong own-motion detections and two have
    weaker host-consistent motion. The six new companions have host
    distances of 127--368~pc (median 198~pc). 
    Five secure DA hosts have adopted total ages of
    2.42--6.69~Gyr. Coeval tracks give nominal masses of approximately
    77--81~$M_{\rm Jup}$ for three co-moving L dwarfs; their stellar or
    substellar classifications are model dependent. We retain 12
    spectroscopic systems spanning M6--T6 and 34 additional photometric
    candidates. A T6 candidate makes GD~491 a potential hierarchical
    triple with two wide low-mass companions. An M9 companion recovered
    despite an automated galaxy label demonstrates the value of
    independent spectral classification.}
   {Euclid DR1 extends resolved wide-companion searches to several
    hundred parsecs. These systems, candidates, and sensitivity estimates
    support future completeness calculations, while new epochs and
    spectra will test membership and expand the coeval benchmark sample.}


   \maketitle
\nolinenumbers
%======================================================================
\section{Introduction}
\label{sec:intro}

Ultracool dwarfs (UCDs) occupy the coolest part of the stellar and
substellar sequence, encompassing objects with spectral types M7 and
later and effective temperatures below approximately 2700 K
\citep{Kirkpatrick2005,Cushing2011}. At these temperatures, molecules
and condensates shape the emitted spectrum, shifting much of the flux
into the near-infrared and producing distinctive absorption features.
The sequence from late-M through L and T to Y dwarfs includes the
lowest-mass stars and brown dwarfs (BDs), and traces increasingly cool
atmospheres with different chemical and cloud properties. UCDs
therefore offer a means of investigating atmospheric physics in an
extreme temperature regime, as well as the formation and evolution of
objects near and below the hydrogen-burning limit.

For BDs, the absence of sustained hydrogen fusion leads to continuous
cooling and fading. Their luminosities and effective temperatures
therefore depend on both mass and age, while atmospheric composition,
clouds, and mixing leave additional imprints on their spectra.
Consequently, observations of an isolated field object do not generally
yield a unique solution for its fundamental parameters
\citep[e.g.][]{Burrows2001}. Independent age constraints provide a
means of breaking this degeneracy and testing atmospheric and
evolutionary models. Wide companions to white dwarfs (WDs) are
particularly valuable in this respect, because the WD provides an age
estimate that is independent of the UCD atmosphere
\citep{Becklin1988, Dayjones2011}.

At sufficiently large separations, a companion can survive the
evolution of the WD progenitor without significant interaction, moving
outwards as the primary loses mass. The two objects then share the same
age and distance and approximately the same initial chemical
composition, while their subsequent evolution remains essentially
independent \citep{Luhman2011,Zhang2020}. The system age can be
estimated by combining the WD cooling time with the main-sequence
lifetime of its progenitor, inferred using an initial--final mass
relation \citep[e.g.][]{Cummings2018,Bedard2020}. For systems
containing a pulsating WD, asteroseismology can additionally constrain
the WD's mass and internal structure, providing an independent test of
the cooling models used to estimate the system age \citep{Corsico2019, Fu2013}.
Together, these measurements provide an independent age and distance for
the UCD and external constraints for atmospheric and evolutionary models.
Wide WD+UCD
systems therefore serve both as benchmarks for cool atmospheres and as
records of the survival of low-mass companions through
post-main-sequence evolution.

Despite this potential, wide WD+UCD systems remain scarce. Most known
examples have been identified in the solar neighbourhood, either as
resolved nearby systems or through common proper motion in infrared
surveys \citep[e.g.][]{Meisner2020, Rothermich2024}.
\citet{Bravo2025} reported 31 resolved candidate systems, with follow-up
near-infrared spectroscopy for four companions. At the cooler L/T/Y end,
the spectroscopic census is particularly small: only 11 wide systems had
spectroscopically confirmed secondaries before the recent study by
\citet{Casewell2026}. That study added ten co-moving WD--substellar
systems, six with spectra of both components. Even with these additions,
the well-characterised sample remains small.

Common-proper-motion searches typically require measurable
motions for both components and therefore favour systems bright enough
to be detected in optical or infrared surveys. The limited depth of
all-sky near-infrared surveys, the coarse angular resolution of
mid-infrared imaging, and the incomplete sky coverage of deeper
ground-based observations further restrict the available discovery
space. Gaia provides precise parallaxes and proper motions for large WD
samples \citep{Gentile2021}, but many UCD companions are too
faint to have Gaia detections of their own. Deeper, higher-resolution
infrared observations, combined with spectroscopy and multi-epoch
astrometry, are needed to expand the sample.

Euclid DR1-Foundation complements earlier infrared surveys by combining
deep, high-resolution imaging with near-infrared spectroscopy over a
wide area \citep{Aussel2026,Tereno2026}. Covering approximately
1900 deg$^2$ of the Wide Survey, the release provides high-resolution
$I_E$ imaging, deep $Y_EJ_EH_E$ photometry, and slitless spectroscopy
from the Near-Infrared Spectrometer and Photometer (NISP). The
near-infrared depth extends the search to companions that would remain
undetected in shallower surveys, enlarging the accessible ranges of
companion luminosity and host distance. For sufficiently wide pairs,
the companion can be spatially separated from the WD, yielding
independent positions and near-infrared photometry within the same
survey. Where NISP red-grism spectra are available, their
1.2--1.9\,$\mu$m coverage includes the strong H$_2$O and CH$_4$
absorption features used for UCD classification
\citep{Dominguez2026}. Earlier near- and mid-infrared epochs can then be
combined with the Euclid positions and Gaia astrometry to test whether
a companion shares the motion of its candidate WD host.

In this paper, we use these capabilities to carry out a systematic
search for spatially resolved, wide UCD companions to Gaia EDR3 WDs in
Euclid DR1-Foundation. We combine Euclid photometry and available NISP
spectra with multi-epoch astrometry to identify and classify candidates
and assess their physical association. The search recovers two
published benchmarks and identifies six new UCD companions. Together
with an additional M6 association, these yield nine astrometrically
associated systems: seven with strong own-motion detections and two
with weaker but consistent motion. The associated systems extend to WD distances of several hundred
parsecs. A further 34 photometric candidates provide targets for future
spectroscopic and astrometric follow-up.

The paper is organised as follows. Section~\ref{sec:data} describes the
data and sample selection. Sections~\ref{sec:confirm} and
\ref{sec:physical} present the candidate characterisation and the
physical properties of the spectroscopic systems, respectively. We
discuss the broader implications in Section~\ref{sec:discussion} and
summarise our conclusions in Section~\ref{sec:conclusions}.

%======================================================================
\section{Data and sample selection}
\label{sec:data}

\subsection{Euclid DR1-Foundation data}
We use Wide Survey imaging, catalogue, and spectroscopic products from
Euclid DR1-Foundation, released in November 2026
\citep{EuclidDR1, Aussel2026,Tereno2026}. Approximately 1900 deg$^2$ passed
validation in higher-level processing. The Visible Imager (VIS) provides
broad-band $I_E$ imaging over 0.53--0.92 $\mu$m at an angular resolution
of approximately 0.18 arcsec \citep{Cropper2025}. The Near-Infrared
Spectrometer and Photometer (NISP) provides $Y_E$, $J_E$, and $H_E$
imaging, with nominal Wide Survey median 5$\sigma$ point-source depths
of 24.3, 24.5, and 24.4 AB mag, respectively, as well as slitless
spectroscopy \citep{Scaramella2022}. The NISP-S red-grism passband
covers approximately 1.21--1.89\,$\mu$m \citep{Jahnke2025}.

From the Wide Survey MER final catalogue, we use source positions,
detection-quality and morphology measurements, VIS PSF-fitting fluxes,
and NIR aperture fluxes. The latter are measured within apertures with a
diameter of twice the point-spread-function full width at half maximum
on PSF-matched images. MER flux densities $f$ are expressed in $\mu$Jy
and converted to AB magnitudes using
$m=23.9-2.5\log_{10}(f/\mu{\rm Jy})$. We also use the combined
one-dimensional NISP-S spectra (COMBSPEC), including the flux density,
variance, and per-bin \texttt{MASK} and \texttt{QUALITY} information.
The \texttt{QUALITY} array measures extraction completeness on a 0--1
scale. Using \texttt{Eummy}, we generated natural-colour RGB cutouts
from the $I_E$, $Y_E$, $J_E$, and $H_E$ images for visual inspection of
the candidates and their surrounding fields.

\subsection{Gaia white-dwarf parent sample}
Our parent sample was drawn from the Gaia EDR3 white-dwarf catalogue of
\citet{Gentile2021}. We selected sources with $P_{\rm WD}>0.75$,
where $P_{\rm WD}$ is the catalogue probability that an object is a
white dwarf, yielding 359,073 high-confidence candidates across the full
sky. We applied no additional cuts on Gaia colour or parallax
significance, preserving the cooling sequence and sources with weak
parallax constraints. Among hosts with H-atmosphere solutions, the
median catalogue mass is approximately $0.6\,M_\odot$. A small number
of Gaia WDs (16 of 15,192) have more than one accepted MER match within
the same tile, resulting in additional host records. We retain these
records for the neighbour search but use unique Gaia source identifiers
for host-sample statistics, so that no distinct WD is double-counted.
We verified that these duplicate records do not affect the final
candidate sample or any of the results presented below.

\subsection{WD--Euclid association and neighbour search}
\begin{figure}[t]
\centering
\includegraphics[width=0.45\textwidth]{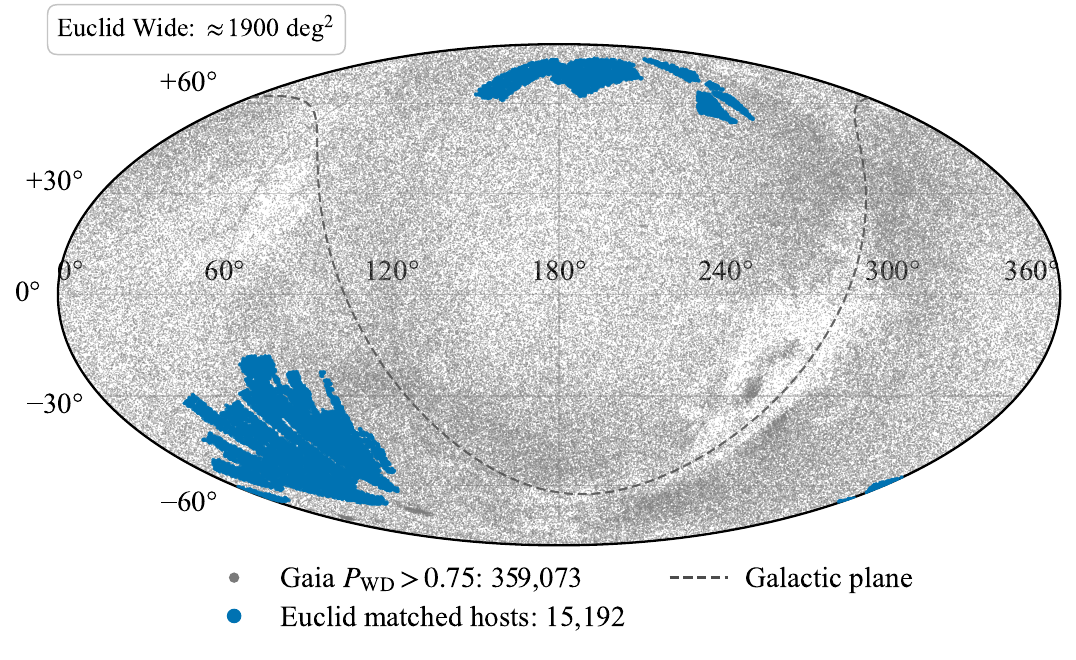}
\caption{Sky distribution of the Gaia EDR3 white-dwarf parent sample
and the Euclid-associated host sample in an equatorial Mollweide
projection. Grey points show the 359,073 parent sources with
$P_{\rm WD}>0.75$; blue points show the 15,192 associated hosts. The dashed
curve marks the Galactic plane. The validated Wide Survey area is
approximately 1900 deg$^2$, or 4.6 per cent of the sky.}
\label{fig:gaia_euclid_sky}
\end{figure}

We propagated the Gaia positions from the EDR3 reference epoch J2016.0
to the measured reference epoch of each Euclid tile using
\texttt{astropy}'s \texttt{apply\_space\_motion}
\citep{Astropy2013, Astropy2018, Astropy2022, Gaia2021}. We adopted zero radial
velocities, replaced missing proper motions with zero, and used a nominal
parallax of 0.1 mas where the measured value was invalid. The propagated
positions were cross-matched to the MER centroid coordinates using a
0.5 arcsec association tolerance. Figure~\ref{fig:gaia_euclid_sky} shows
the sky distribution of the parent and Euclid-associated samples.

For the WD counterparts, we rejected sources with VIS flags indicating
contamination or bad pixels, saturation, or proximity to an image edge.
Sources flagged only as deblended were retained. We further required an
$H_E$ signal-to-noise ratio greater than 5 and $16.5<H_E<24.0$ mag. The
morphology selection used
$\mu\equiv\texttt{MUMAX\_MINUS\_MAG}
=\texttt{MU\_MAX}-\texttt{MAG\_STARGAL\_SEP}$, the difference between
the peak surface brightness and the magnitude used for star--galaxy
separation, together with the MER ellipticity $\epsilon$. We required
$\mu<-0.5$, $\epsilon<0.5$, and $\texttt{POINT\_LIKE\_PROB}>0.5$ when
available.

For each selected host, we searched the assigned MER tile for resolved
neighbours around the propagated WD position. For the neighbour search,
distances were taken from the Gaia EDR3 geometric distance estimates when
available and otherwise from the inverse parallax \citep{Bailerjones2021};
we denote this search distance by $d_{\rm search}$. For $d_{\rm search}$
in pc, the outer search radius was
\begin{equation}
  \theta_{\rm search}=\mathrm{clip}\!\left(\frac{3000\ {\rm au}}{d_{\rm search}},
                                      1\arcsec,60\arcsec\right),
\end{equation}
where the $\mathrm{clip}$ operation restricts the outer radius to the range
1--60 arcsec. We retained neighbours with angular separations
$1\arcsec<\theta<\theta_{\rm search}$. For a non-empty annulus, with
$\theta$ in arcseconds and $s=d_{\rm search}\theta$ in au, these limits
correspond to $s_{\min}=d_{\rm search}\times1\arcsec$ and
$s_{\max}=\min(3000,60d_{\rm search})$ au. The 1 arcsec inner limit
excludes the WD detection itself and defines the inner boundary of the
resolved-neighbour search. The 60 arcsec cap sets the outer radius for
hosts closer than 50 pc; between 50 and 3000 pc, the outer radius
corresponds to a projected separation of 3000 au. All 6,903 assigned
tiles were searched, yielding 360,466 neighbour-pair records around
14,317 unique hosts. The remaining 875 unique hosts had no MER neighbour
within the annulus.

To refine the host distances and projected separations, we
cross-matched the final candidate hosts against Gaia DR4 and adopted
parallax-based distances, $d_{\rm DR4}=1000/\varpi$ pc, using
parallaxes $\varpi$ in mas with $\varpi/\sigma_\varpi\geq5$ \citep{Gaia2026}. All hosts
satisfy this criterion, and their projected separations were calculated
as $s=d_{\rm DR4}\theta$. Shifting the DR4 parallaxes by $\pm0.02$ mas as
a sensitivity test changes the host distances and projected separations by
at most 1.1 per cent.

\subsection{UCD candidate selection}
\label{sec:selection}
We selected companion candidates using their observed
$I_EY_EJ_EH_E$ colours and two point-source morphology criteria,
$P_{\rm K}$ and $P_{\rm Z}$, based on the $\mu$ and $\epsilon$ cuts of
\citet{Kiwy2026} and \citet{Zerjal2026}, respectively:
\begin{align}
  P_{\rm K}:&\quad \epsilon<0.5,\quad -3.10\leq\mu\leq-0.90,\\
  P_{\rm Z}:&\quad \epsilon<0.2,\quad -3.25\leq\mu\leq-2.65 .
\end{align}
We paired the broader $P_{\rm K}$ criterion with the methane-sensitive
T-dwarf colour branch and the stricter $P_{\rm Z}$ criterion with the red
optical--infrared branches. The T-dwarf and red M/L/T colour cuts follow
\citet{Kiwy2026} and \citet{Zerjal2026}, respectively, while the Y-dwarf
window is based on the model-predicted locus discussed by
\citet{Zerjal2026}.

We required a $J_E$ signal-to-noise ratio of at least 10 and at least one
of the following three branches:
\begin{itemize}
  \item a T-dwarf branch with $0.1\leq Y_E-J_E\leq0.9$,
  $J_E-H_E<-0.1$, and $P_{\rm K}$;
  \item a red M/L/T branch with $I_E-Y_E>2.5$ and $P_{\rm Z}$;
  \item a Y-dwarf branch with $I_E-Y_E>4.0$,
  $-1.5<Y_E-H_E<-0.5$, and $P_{\rm Z}$.
\end{itemize}
For the T-dwarf branch, we additionally required $I_E-Y_E>2.5$, a
non-finite $I_E-Y_E$ colour, or an $I_E$ signal-to-noise ratio below 3.
This optical condition rejects securely detected blue sources while
retaining optically faint T-dwarf candidates. Finally, we applied the same
VIS quality-flag rejection used for the WD counterparts.

\begin{figure*}[t]
\sidecaption
\centering
\includegraphics[width=0.7\textwidth]{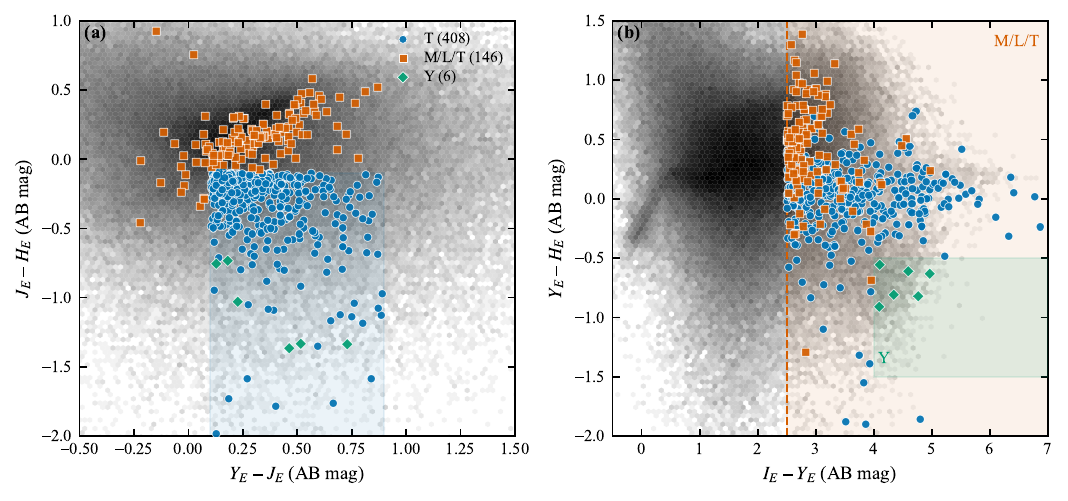}
\caption{Colour-space selection of UCD candidates. Grey hexagons show
the logarithmic density of the 360,466 neighbour-pair records, and
coloured points show the 560 selected candidate pair records. Colours
indicate mutually exclusive display classes: Y (green diamonds), T (blue
circles), and red M/L/T only (orange squares). Overlapping branches are
displayed with priority Y, T, and red M/L/T, respectively. Panel (a) shows $Y_E-J_E$ versus
$J_E-H_E$, including the T-dwarf colour window. Panel (b) shows
$I_E-Y_E$ versus $Y_E-H_E$, including the red M/L/T and Y-dwarf colour
regions. The shaded areas indicate the colour conditions; the $J_E$
signal-to-noise, morphology, and quality-flag criteria are also applied.}
\label{fig:ucd_colour_selection}
\end{figure*}

This preliminary selection yielded 560 candidate pair records, comprising
550 unique Euclid sources around 495 unique WD hosts. The counts differ
because some hosts have multiple candidates and some Euclid sources occur
in more than one host--candidate pair. Second-epoch astrometric tests
are available for 102 of the 560 candidate records (18 per cent), and
NISP-S spectra for 118 (21 per cent), of which 22 yield template
classifications. Section~\ref{sec:confirm} presents the spectral
classification and common-proper-motion assessment.
Figure~\ref{fig:ucd_colour_selection} illustrates the candidate
distribution in the colour spaces used by the three selection branches.

The faintest selected candidates reach $J_E\simeq24.11$; we adopt
$J_{\lim}=24.11$ as an empirical magnitude limit for distance estimates.
For a companion with absolute $J_E$-band magnitude $M_J$, the nominal
maximum detection distance is
\begin{equation}
  d_{\max}=10^{(J_{\lim}-M_J)/5+1}\ {\rm pc}.
\end{equation}
Using the empirical absolute-magnitude scale of \citet{Dupuy2012} as a
guide, we adopt representative $M_J$ values of 14.5 and 17.0 for L and T
dwarfs, respectively, and $M_J=20.0$ for Y dwarfs. These values correspond
to $d_{\max}\simeq840$, 260, and 70 pc. Together with the physical
separation window described above, these distance estimates outline the
region in which the search is sensitive to wide companions.

The forward simulation described in Sect.~\ref{sec:membership} also
quantifies the candidate-selection efficiency. Of 140,000 injected
companions, 20,321 pass the colour, morphology, and signal-to-noise
selection, an overall efficiency of 14.5 per cent. Across projected
separations of 0--3000~au, the binned efficiencies range from 0.127 to
0.153. Together with the detection limits and search window, these
efficiencies characterise the sensitivity of the preliminary candidate
selection.

%======================================================================
\section{Candidate characterisation}
\label{sec:confirm}

\subsection{Astrometric measurements}
\label{sec:astrometry}
We used the Gaia EDR3 astrometry of the WD hosts as the reference for
common-proper-motion tests. Companion candidates were cross-matched with
VISTA Hemisphere Survey (VHS) DR3 $J$-band detections
\citep{Mcmahon2013} and CatWISE2020 \citep{Eisenhardt2020, Marocco2021}. These catalogues
provide earlier infrared positions, and CatWISE2020 also provides
proper-motion measurements. Initial fixed-cone matches used radii of
1.5\arcsec\ for VHS and 2\arcsec\ for CatWISE2020. The quality selection
required a stellar VHS merged class and $|{\Delta J}|<0.5$ mag, where
$\Delta J=J_{\rm VHS,AB}-J_E$ after converting the VHS magnitude from
Vega to AB. For CatWISE2020, we required a $W2$-band (4.6 $\mu$m)
signal-to-noise ratio greater than 5.

To recover high-proper-motion systems, we repeated the search using the
host proper motion to predict the companion position at each external
observation epoch. The initial search radius was expanded according to
the predicted displacement, and detections were accepted within
0.35\arcsec\ of the predicted VHS position or 0.40\arcsec\ of the
predicted CatWISE2020 position. For the VHS matches, we measured the
proper motion from the position difference between the earlier VHS epoch
and the tile-specific Euclid epoch,
\begin{equation}
  \boldsymbol{\mu}=\frac{\boldsymbol{x}_{\rm Euclid}-
  \boldsymbol{x}_{\rm VHS}}{\Delta t},
\end{equation}
where $\boldsymbol{x}=(\alpha\cos\delta,\delta)$ is the sky-position
vector, $\alpha$ and $\delta$ are right ascension and declination, and
$\Delta t$ is the epoch difference. The median VHS time baseline was
approximately 10.9 yr. CatWISE2020 supplied catalogue proper motions and
their uncertainties. The host proper motions used in the confirmation
tests remained the Gaia EDR3 values.

When both catalogues provided a match, we adopted the VHS measurement;
CatWISE2020 was used only when no VHS source passed the position and
quality cuts. Within each channel, the detection closest to the predicted
position was selected before applying any proper-motion gate. For each
companion, we then calculated
\begin{align}
  n_{0} &= \left(\boldsymbol{\mu}^{\mathsf T}C_\mu^{-1}
  \boldsymbol{\mu}\right)^{1/2},\\
  n_{\rm com} &= \left[\Delta\boldsymbol{\mu}^{\mathsf T}
  (C_\mu+C_{\rm host})^{-1}\Delta\boldsymbol{\mu}\right]^{1/2},
  \qquad \Delta\boldsymbol{\mu}=\boldsymbol{\mu}-
  \boldsymbol{\mu}_{\rm host}.
\end{align}
Here $\boldsymbol{\mu}=(\mu_\alpha,\mu_\delta)$ is the companion
proper-motion vector, and $C_\mu$ and $C_{\rm host}$ are the companion
and host proper-motion covariance matrices. The statistic $n_0$ measures
the significance of the companion's motion relative to zero, while
$n_{\rm com}$ measures the companion--host proper-motion difference in
units of the combined uncertainty. Larger $n_0$ values indicate more
significant motion, while smaller $n_{\rm com}$ values indicate closer
agreement with the host.

For VHS, we adopted an isotropic positional
uncertainty of 0.15 arcsec and estimated the Euclid uncertainty in each
coordinate as ${\rm FWHM}/(2.355\,{\rm S/N}_{J_E})$. The proper-motion
covariance was $C_\mu=(C_{\rm VHS}+C_{\rm Euclid})/\Delta t^2$. For
CatWISE2020, the catalogue proper-motion uncertainties were used to
construct $C_\mu$. The host covariance was constructed from the Gaia EDR3
uncertainties with zero off-diagonal correlation. Varying the assumed
correlation coefficient between $-0.5$ and $0.5$ changed $n_{\rm com}$ by
less than 0.003 and altered no classifications.

To quantify the effect of high proper motion on fixed-cone matching, we
examined the 164 candidates with host distances within 100 pc. The
predicted epoch displacement exceeded the original fixed-cone radius for
70 VHS and 41 CatWISE2020 cases in this nearby subsample. Across the full
candidate sample, the propagated search gave 14 accepted associations.

The UKIRT Hemisphere Survey (UHS) DR3 provided an additional
northern-sky check \citep{Schneider2025}. The 19 northern candidates
without proper-motion measurements span $J_{\rm AB}=21.85$--23.61 and are
all fainter than its approximate $J_{\rm AB}=21.4$ limit. Gaia DR4
supplied optical positions for a small bright subset. The remaining gaps in second-epoch coverage primarily affect
faint and northern candidates.

Because counterpart selection around host-propagated positions affects the
null distributions of the astrometric statistics, we calibrated the
astrometric criteria using 5,000 host-permutation realisations of the
observed candidate fields. Each realisation reassigned the host proper
motions and covariances between distinct hosts, preserved the candidate
positions and local VHS and CatWISE2020 catalogues, and repeated the
complete matching and selection procedure. Half of the realisations were
used for calibration and half for validation.

For the nominal two-dimensional 95 per cent consistency cut of
$n_{\rm com}<2.448$, the astrometric calibration gave a strong own-motion
threshold of $n_0>3.30$, chosen to keep the expected false-positive
fraction in the strong sample below 5 per cent. Seven systems satisfy
this criterion and form the strong own-motion sample. Seven additional
records are consistent with their host motions but do not meet this
threshold, while the remaining 88 tested records fail the joint
astrometric criteria.

The independent validation realisations predict 0.316 chance-selected
records per 560-candidate search. Relative to the seven observed strong
systems, this corresponds to an estimated false-positive fraction of
4.5 per cent. For comparison, the nominal two-dimensional 95 and 99 per
cent own-motion thresholds, $n_0>2.448$ and $n_0>3.035$, select eight and
seven systems, respectively, when applied with the same $n_{\rm com}$
cut.

\subsection{Candidate classification}
\label{sec:classification}
We classified the candidates using astrometric, spectral, photometric, and
image evidence, with spectral template fitting providing the primary
classification of the companion wherever usable NISP-S spectra were
available. Candidates without usable spectra were assessed from their
photometry, morphology, and images. The astrometric analysis separates
strong own-motion detections from associations with consistent but weaker
motion. We also computed a continuous membership score before visual
curation, $P_{\rm bound}$, for every system, as described in
Sect.~\ref{sec:membership}.

\subsubsection{Spectroscopic systems}
\label{sec:spectroscopic}
We fitted the NISP-S spectra over 1.25--1.85\,$\mu$m with SpeX prism
templates from SPLAT \citep{Burgasser2017}. Bins with a nonzero
\texttt{MASK} flag, zero \texttt{QUALITY}, or non-finite fluxes were
excluded. The observed spectra and templates were normalised by their
median continua. Each template was degraded to the
adopted resolving power of $R=380$, interpolated onto the observed
wavelength grid, and fitted with an analytically optimised flux scale
factor.

\begin{figure*}[p]
\centering
\providecommand{\CandSpec}[1]{%
\includegraphics[width=0.31\textwidth]{#1}}
\begin{tabular*}{\textwidth}{@{\extracolsep{\fill}}ccc}
\CandSpec{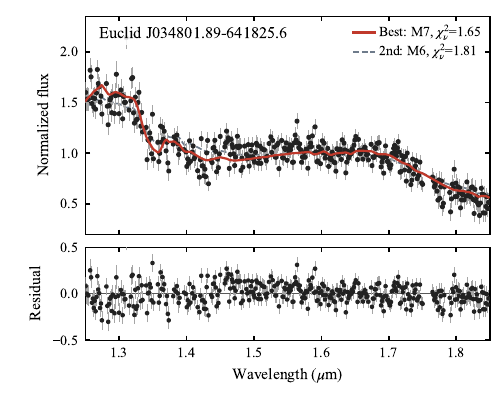} & \CandSpec{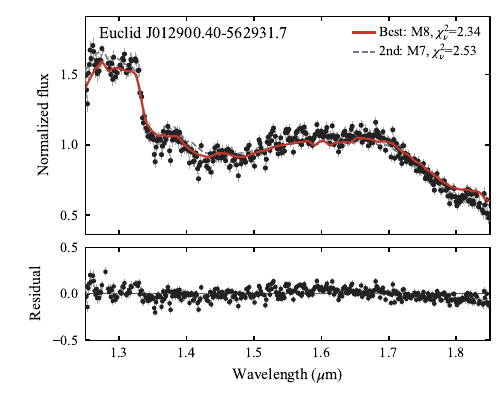} & \CandSpec{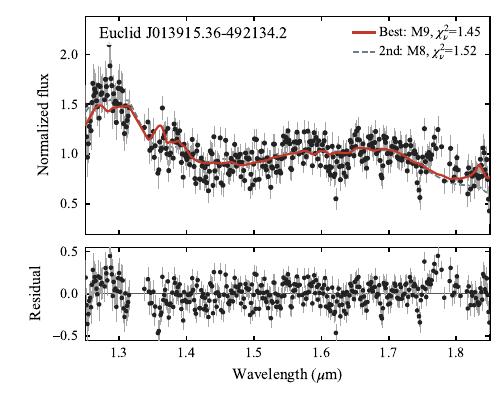} \\[0pt]
\CandSpec{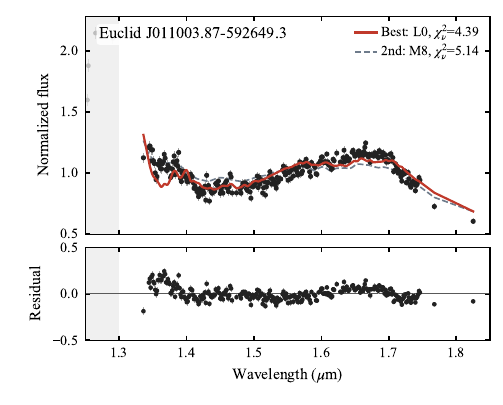} & \CandSpec{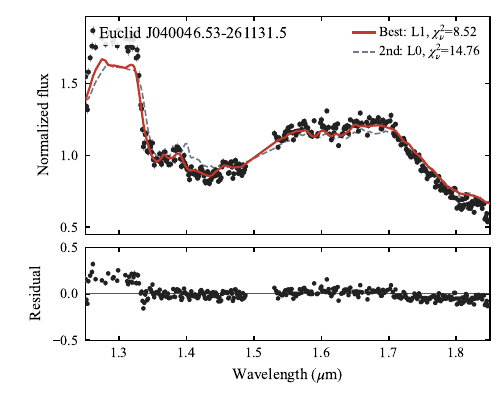} & \CandSpec{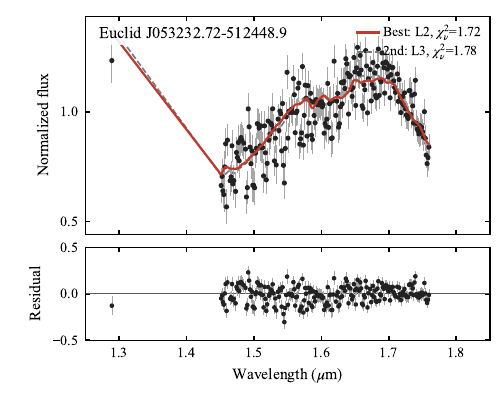} \\[0pt]
\CandSpec{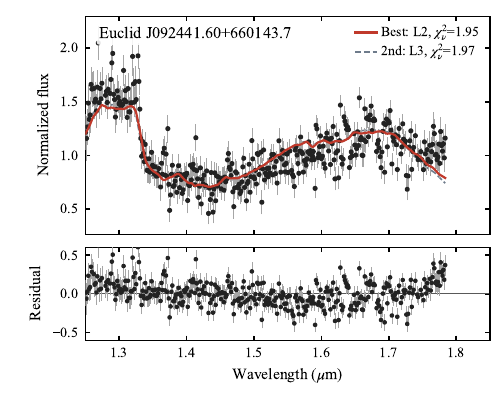} & \CandSpec{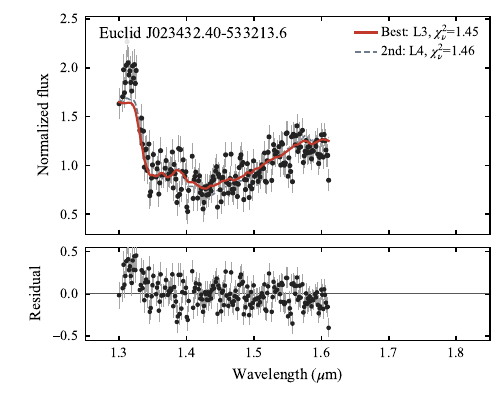} & \CandSpec{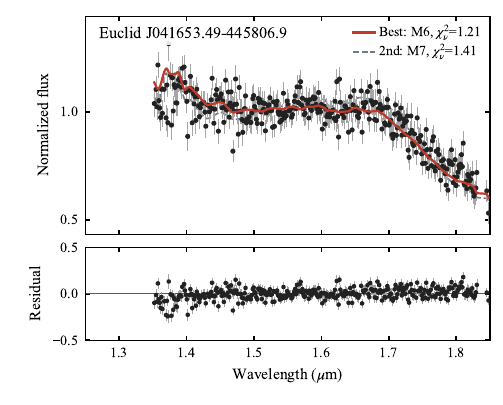} \\[0pt]
\CandSpec{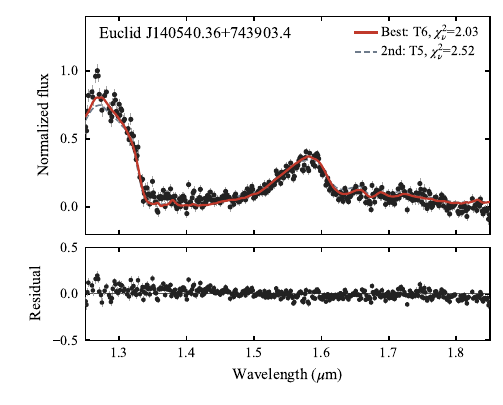} & \CandSpec{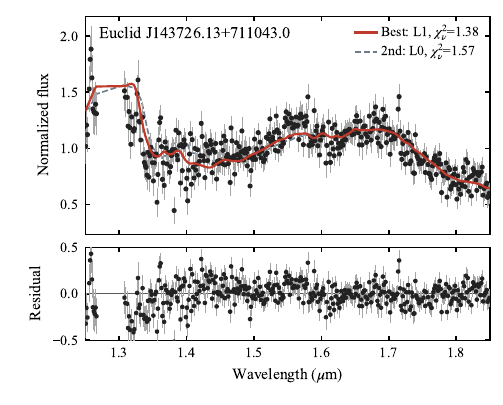} & \CandSpec{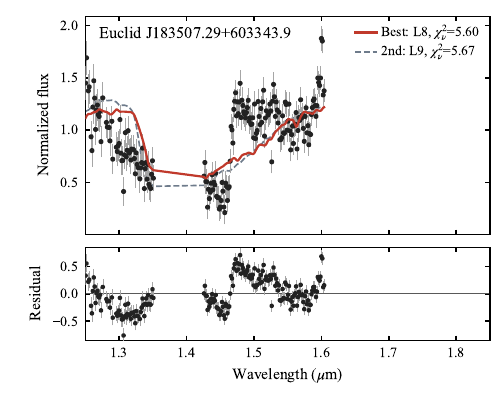} \\[0pt]
\end{tabular*}

\caption{NISP-S spectra and template fits for the 12 spectroscopic
systems. Panels are ordered C01--C12 from left to right and top to
bottom. Black points with grey $1\sigma$ error bars show the observed
1.25--1.85\,$\mu$m spectra. Solid red and dashed grey curves show the
best- and second-best-fitting SpeX templates; lower panels show the
observed-minus-best-fit residuals. The quoted reduced $\chi_\nu^2$ values
use inverse-variance weights multiplied by continuous \texttt{QUALITY}
values normalised to unit mean. C01--C09 are astrometrically associated
systems, while C10--C12 are spectroscopic candidates. All spectra except
C10 are normalised by their median continua; C10 is normalised to the
maximum flux in its 1.25--1.32\,$\mu$m $J$-band peak. The
1.24--1.30\,$\mu$m interval affected by a spike artefact in C04 is shown
in light grey and excluded from the fit.}
\label{fig:spectra}
\end{figure*}

Initial template selection used an inverse-variance $\chi^2$ statistic.
For the final fits shown in Fig.~\ref{fig:spectra}, the inverse-variance
weights were multiplied by the continuous \texttt{QUALITY} values,
normalised to unit mean over the retained bins:
\begin{equation}
\chi^2=\sum_i\frac{q_i}{\bar{q}}\frac{(f_i-a t_i)^2}{\sigma_i^2},
\end{equation}
where $f_i$, $t_i$, and $\sigma_i$ are the observed flux, template flux,
and flux uncertainty, respectively, $a$ is the fitted scale factor, and
$q_i$ and $\bar{q}$ are the bin \texttt{QUALITY} and its mean over the
retained bins. For the systems retained here, this weighting did not
change the adopted best-fitting classifications. We examined the best- and
second-best-fitting templates, the fit residuals, and the broad molecular
absorption features to assign spectral types and assess the reliability of
each fit. Spectra
without sufficient wavelength coverage or signal for a meaningful
template comparison were left unclassified. Of these 22 classified
spectra, 12 form the spectroscopic sample presented below. Two poor fits
remain among the photometric candidates with classification flags, four
are rejected by astrometry, and four by image inspection.

For each companion with a stellar spectral type and an available
absolute-magnitude calibration, we estimated a spectrophotometric distance
from the observed $J_E$ magnitude and the mean absolute $J_E$-band
magnitude $M_J$ of the corresponding spectral-type bin in the empirical
$M_J$--spectral-type relation \citep{Dupuy2012, Dominguez2026}:
\begin{equation}
d_{\rm sp}=10^{(J_E-M_J+5)/5}\ {\rm pc}.
\end{equation}
For the late-M and early-L bins, which lack empirical distance anchors,
we supplemented the relation with the \citet{Dupuy2012} 2MASS $J$-band
calibration, converted to Euclid $J_E$ AB magnitudes using synthetic
template photometry and anchored to the empirical relation at later types.
The quoted uncertainties reflect the dispersion of $M_J$ within each
spectral-type bin. These distances are independent of the host parallaxes
and enter the distance-consistency term of $P_{\rm bound}$, as described in
Sect.~\ref{sec:membership}.

The 12 retained spectroscopic systems shown in
Table~\ref{tab:spectroscopic} comprise nine astrometrically associated
systems and three additional candidates. The associated systems, C01--C09,
include eight UCDs and one M6 dwarf. Seven systems, C02--C08, have strong
own-motion detections; C01 and C09 also have proper motions consistent
with their hosts, but do not reach the strong threshold. C04 and C05
correspond to the published benchmarks of \citet{Rothermich2024} and
\citet{Bravo2025}, respectively.

\begin{figure*}[p]
\centering
\providecommand{\CandRGB}[1]{%
\includegraphics[width=0.225\textwidth]{#1}}
\begin{tabular*}{\textwidth}{@{\extracolsep{\fill}}cccc}
\CandRGB{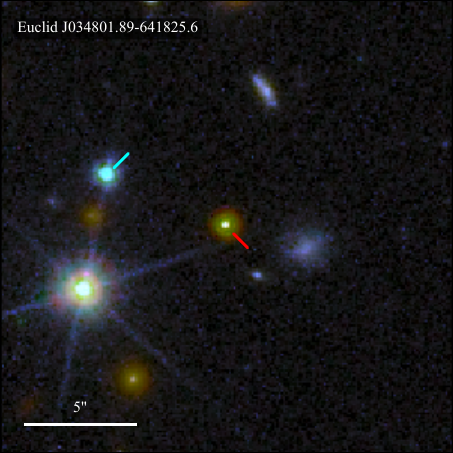} & \CandRGB{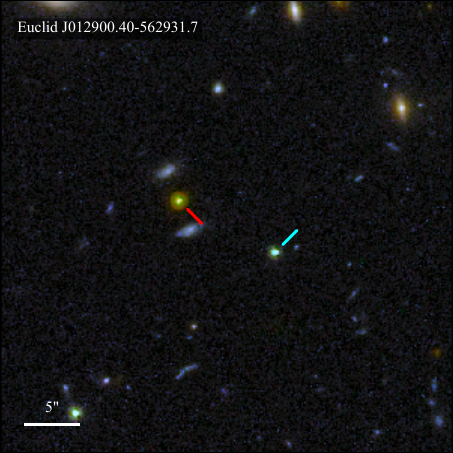} & \CandRGB{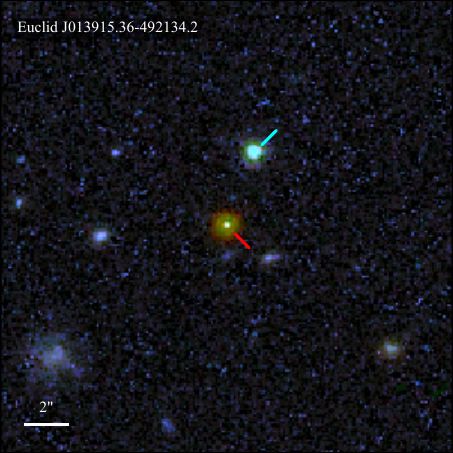} & \CandRGB{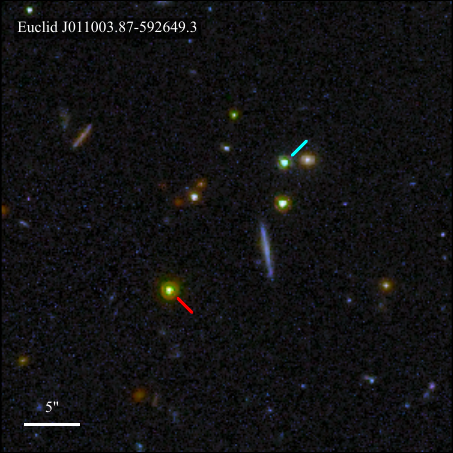} \\[3pt]
\CandRGB{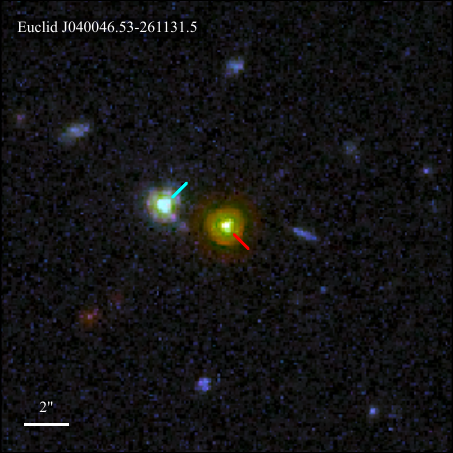} & \CandRGB{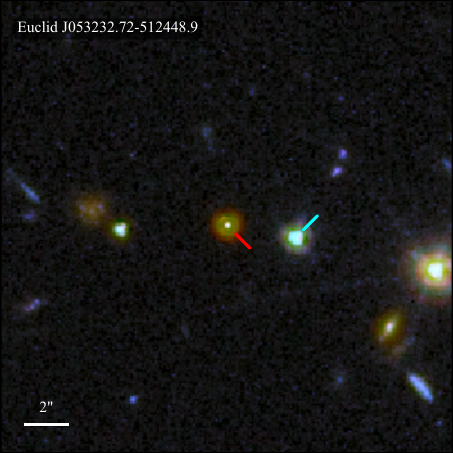} & \CandRGB{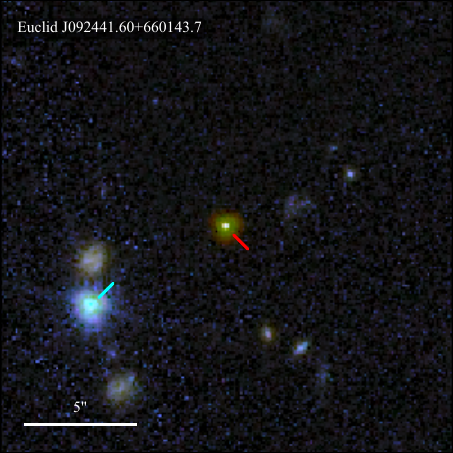} & \CandRGB{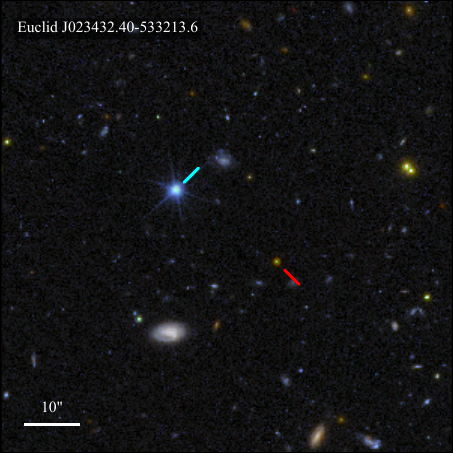} \\[3pt]
\CandRGB{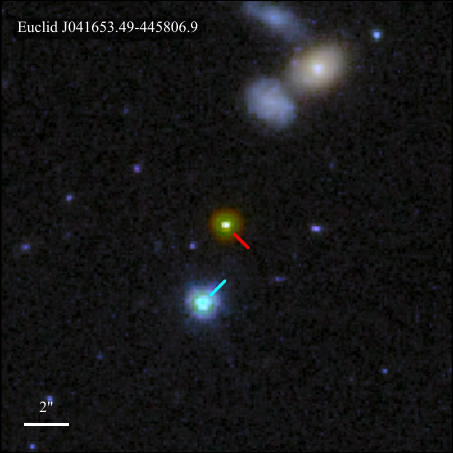} & \CandRGB{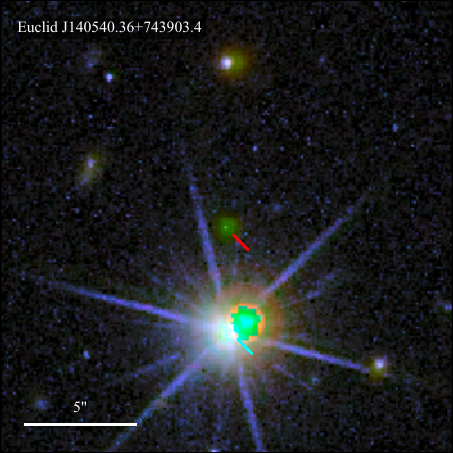} & \CandRGB{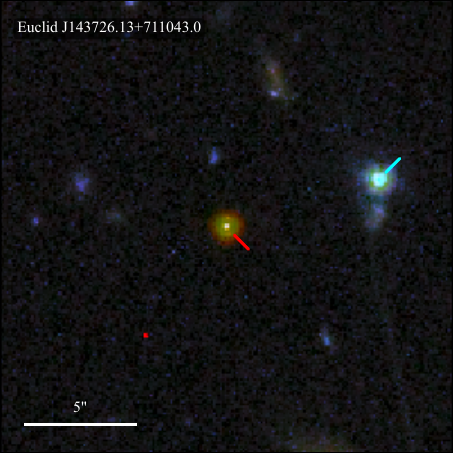} & \CandRGB{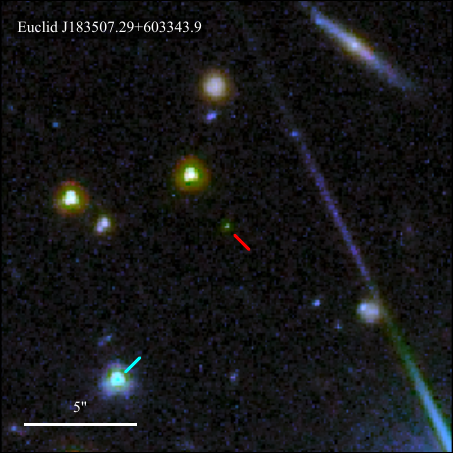} \\[3pt]
\end{tabular*}

\caption{Euclid natural-colour cutouts of the spectroscopic systems. Panels are ordered C01--C12 from left to right and top to bottom. The Eummy composites use $B=I_E$, $G=(Y_E+J_E)/2$, and $R=H_E$, with an $I_E$-dominated adaptive luminance channel. North is up and east is left. Cyan and red tick marks identify the WD and companion, respectively. The field of view is 20 arcsec, except for C02 and C04 (40 arcsec) and C08 (80 arcsec). The white scale bars are 5 arcsec, except for C03, C05, C06, and C09 (2 arcsec) and C08 (10 arcsec).}
\label{fig:spectroscopic_rgb}
\end{figure*}

C10--C12 remain spectroscopic candidates, with membership scores before
visual curation spanning $P_{\rm bound}=0.835$--0.996. C10 and C12 lack
second-epoch measurements, while C11 has a proper motion consistent with
its host ($n_{\rm com}=0.59$) but no significant own-motion detection
($n_0=0.33$). Additional astrometry will provide direct tests of their
membership. The spectra and template fits are shown in
Fig.~\ref{fig:spectra}, with corresponding RGB images in
Fig.~\ref{fig:spectroscopic_rgb}. We derive the physical properties of
all 12 systems in Sect.~\ref{sec:physical}.

% generated by build_candidate_tables.py; do not edit by hand
% requires \usepackage{multirow}
\begin{table*}[p]
\scriptsize
\setlength{\tabcolsep}{1.5pt}
\renewcommand{\arraystretch}{1.1}
\caption{Spectroscopic systems. Each system occupies two rows: the white dwarf host (top) and the companion (bottom); system-level quantities are merged across the pair.}
\label{tab:spectroscopic}
{\centering
\begin{tabular}{llrrrrrlrrrrp{2.2cm}}
\hline\hline
ID & Name & RA & Dec & $\mu_\alpha$ & $\mu_\delta$ & $d$ & SpT & sep & $s$ & $n_{\rm com}$ & $P_{\rm bound}$ & Notes \\
 & & (deg) & (deg) & (mas\,yr$^{-1}$) & (mas\,yr$^{-1}$) & (pc) & & ($^{\prime\prime}$) & (au) & & & \\
\hline
\multirow{2}{*}{C01} & WD J034802.69-641823.45 & 57.011233 & -64.306515 & 16.7$\pm$0.3 & 14.5$\pm$0.3 & 332$\pm$21 & WD & \multirow{2}{*}{5.78} & \multirow{2}{*}{1919} & \multirow{2}{*}{0.98} & \multirow{2}{*}{0.999} &  \\
 & J034801.89-641825.6 & 57.007900 & -64.307113 & 29.6$\pm$19.7 & 28.9$\pm$19.7 & 446$\pm$83 & M7 & & & & & VHS \\
\hline
\multirow{2}{*}{C02} & WD J012859.39-562936.01 & 22.247499 & -56.493336 & -25.6$\pm$1.4 & -39.8$\pm$1.7 & 163$\pm$23 & WD & \multirow{2}{*}{9.63} & \multirow{2}{*}{1565} & \multirow{2}{*}{0.74} & \multirow{2}{*}{1.000} &  \\
 & J012900.40-562931.7 & 22.251671 & -56.492152 & -16.5$\pm$12.6 & -41.9$\pm$12.6 & 259$\pm$48 & M8 & & & & & VHS \\
\hline
\multirow{2}{*}{C03} & WD J013915.21-492130.99 & 24.813402 & -49.358609 & 38.6$\pm$0.5 & 0.0$\pm$0.8 & 368$\pm$48 & WD & \multirow{2}{*}{3.48} & \multirow{2}{*}{1278} & \multirow{2}{*}{1.09} & \multirow{2}{*}{1.000} &  \\
 & J013915.36-492134.2 & 24.814030 & -49.359516 & 50.0$\pm$11.3 & -4.8$\pm$11.3 & 485$\pm$90 & M9 & & & & & VHS; \raisebox{3pt}{\fontsize{5}{6}\selectfont a} \\
\hline
\multirow{2}{*}{C04} & WD J011002.32-592639.24 & 17.509692 & -59.444234 & 213.0$\pm$1.0 & 167.6$\pm$0.9 & 115$\pm$6 & WD & \multirow{2}{*}{15.24} & \multirow{2}{*}{1750} & \multirow{2}{*}{0.77} & \multirow{2}{*}{1.000} &  \\
 & J011003.87-592649.3 & 17.516130 & -59.447031 & 213.0$\pm$13.3 & 177.8$\pm$13.3 & 113$\pm$21 & L0 & & & & & VHS \\
\hline
\multirow{2}{*}{C05} & WD J040046.76-261129.74 & 60.194870 & -26.191597 & -54.0$\pm$0.1 & -105.9$\pm$0.2 & 98$\pm$1 & DA & \multirow{2}{*}{2.94} & \multirow{2}{*}{288} & \multirow{2}{*}{1.14} & \multirow{2}{*}{1.000} &  \\
 & J040046.53-261131.5 & 60.193882 & -26.192086 & -36.7$\pm$18.4 & -117.9$\pm$18.4 & 103$\pm$19 & L1 & & & & & VHS \\
\hline
\multirow{2}{*}{C06} & WD J053232.33-512450.41 & 83.134722 & -51.414003 & 102.8$\pm$0.4 & 138.9$\pm$0.5 & 153$\pm$6 & WD & \multirow{2}{*}{3.06} & \multirow{2}{*}{470} & \multirow{2}{*}{0.06} & \multirow{2}{*}{1.000} &  \\
 & J053232.72-512448.9 & 83.136372 & -51.413600 & 103.5$\pm$10.5 & 138.9$\pm$10.5 & 292$\pm$54 & L2 & & & & & VHS \\
\hline
\multirow{2}{*}{C07} & WD J092442.54+660140.85 & 141.177268 & 66.028016 & 38.4$\pm$0.1 & -90.9$\pm$0.1 & 232$\pm$5 & DA & \multirow{2}{*}{6.97} & \multirow{2}{*}{1615} & \multirow{2}{*}{2.06} & \multirow{2}{*}{1.000} &  \\
 & J092441.60+660143.7 & 141.173345 & 66.028807 & 127.8$\pm$56.9 & -173.0$\pm$61.5 & 309$\pm$57 & L2 & & & & & CatWISE \\
\hline
\multirow{2}{*}{C08} & WD J023434.34-533201.60 & 38.643117 & -53.533780 & 94.5$\pm$0.1 & 93.4$\pm$0.1 & 127$\pm$1 & DA & \multirow{2}{*}{21.97} & \multirow{2}{*}{2795} & \multirow{2}{*}{1.54} & \multirow{2}{*}{0.999} &  \\
 & J023432.40-533213.6 & 38.635039 & -53.537117 & 144.1$\pm$34.7 & 75.8$\pm$31.3 & 144$\pm$13 & L3 & & & & & CatWISE \\
\hline
\multirow{2}{*}{C09} & WD J041653.56-445810.41 & 64.223206 & -44.969558 & 36.5$\pm$0.1 & -1.1$\pm$0.2 & 278$\pm$8 & DA & \multirow{2}{*}{3.60} & \multirow{2}{*}{1001} & \multirow{2}{*}{0.29} & \multirow{2}{*}{0.999} &  \\
 & J041653.49-445806.9 & 64.222907 & -44.968603 & 35.5$\pm$13.6 & 2.7$\pm$13.6 & 434$\pm$80 & M6 & & & & & VHS \\
\hline
\multirow{2}{*}{C10} & WD J140540.47+743859.21 & 211.418664 & 74.649782 & -69.4$\pm$0.1 & -56.7$\pm$0.1 & 56.2$\pm$0.1 & WD & \multirow{2}{*}{4.69} & \multirow{2}{*}{263} & \multirow{2}{*}{--} & \multirow{2}{*}{0.943} & GD491  \\
 & J140540.36+743903.4 & 211.418174 & 74.650960 & -- & -- & 111$\pm$10 & T6 & & & & & \raisebox{3pt}{\fontsize{5}{6}\selectfont b} \\
\hline
\multirow{2}{*}{C11} & WD J143724.79+711045.05 & 219.353303 & 71.179183 & -27.4$\pm$0.3 & 13.1$\pm$0.3 & 187$\pm$5 & WD & \multirow{2}{*}{7.06} & \multirow{2}{*}{1322} & \multirow{2}{*}{0.59} & \multirow{2}{*}{0.996} &  \\
 & J143726.13+711043.0 & 219.358911 & 71.178617 & -12.2$\pm$43.2 & -7.4$\pm$43.2 & 315$\pm$58 & L1 & & & & & CatWISE; \raisebox{3pt}{\fontsize{5}{6}\selectfont a} \\
\hline
\multirow{2}{*}{C12} & WD J183507.95+603337.17 & 278.783137 & 60.560327 & 5.3$\pm$0.3 & -1.6$\pm$0.3 & 256$\pm$9 & WD & \multirow{2}{*}{8.39} & \multirow{2}{*}{2148} & \multirow{2}{*}{--} & \multirow{2}{*}{0.835} &  \\
 & J183507.29+603343.9 & 278.780391 & 60.562213 & -- & -- & 307$\pm$51 & L8 & & & & & \raisebox{3pt}{\fontsize{5}{6}\selectfont a} \\
\hline
\end{tabular}
\par}
\vspace{2pt}
\begin{flushleft}
\footnotesize
\raisebox{3pt}{\fontsize{5}{6}\selectfont a} NISP-S \texttt{spe\_class}=galaxy; our template fit gives a UCD.\\
\raisebox{3pt}{\fontsize{5}{6}\selectfont b} Host Gaia measurements are blended with a nearby red source; see Sect.~\ref{sec:individual_t6}.\\
Host SpT is DA from Gaia XP/Vincent+2024 where available and WD otherwise. Host proper motions are Gaia EDR3 values. Companion PM sources are VHS DR3 $J$+Euclid DR1 (VHS) or CatWISE2020 (CatWISE), with -- indicating no second epoch. $n_{\rm com}$ is the two-dimensional Mahalanobis distance between the companion and host proper motions. $P_{\rm bound}$ is the membership score before visual curation defined in Sect.~\ref{sec:membership}.
\end{flushleft}
\end{table*}

\subsubsection{Photometric candidates}
\label{sec:photometric}
For candidates without usable spectra, we combined Euclid photometry and
morphology with visual inspection of the RGB images. The inspection focused
on the WD--candidate configuration, nearby contaminating sources, and image
artefacts. The 34 retained systems, C13--C46, are shown in
Table~\ref{tab:photometric}. C13--C16 have proper motions consistent with
their hosts but do not reach the strong own-motion threshold. The remaining
30 systems, C17--C46, lack second-epoch astrometry and are retained on the
basis of their photometry, morphology, and images.

We estimated companion spectral types with a random-forest regressor
trained on 169 spectroscopically confirmed Euclid UCDs from the Q1 sample
of \citet{Dominguez2025}, using $Y_E-J_E$, $J_E-H_E$, and $I_E-Y_E$ as
predictors. Five-fold cross-validation yielded a mean absolute error of
1.55 subtypes, with values of 1.08, 1.93, and 3.49 for the 86 M-, 77 L-,
and six T-type training sources, respectively. An external test on ten
spectroscopically classified systems in our spectroscopic sample yielded
1.53 subtypes. For the tabulated SpT values, we quote 16--84\% ranges
obtained by propagating the photometric uncertainties alone. The
model-validation errors and an approximately 0.1-mag $I_E-Y_E$ aperture
systematic between the training and target photometry contribute additional
uncertainty. We therefore emphasise the broad M/L classes rather than
individual subtypes.

Twenty candidates without NISP-S galaxy labels comprise 13 M-type and seven
L-type photometric candidates. The other 14 carry galaxy labels, which we
retain as classification flags rather than stand-alone rejection criteria.
C40 has a formal T1 estimate, but its galaxy label, model-disagreement flag,
and extrapolation flag make it a follow-up target rather than a T-dwarf
identification.

The companion distance ranges in Table~\ref{tab:photometric} were derived
by matching de-reddened $Y_E-J_E$ and $J_E-H_E$ colours to the empirical
$M_J$--spectral-type relation. Their bounds span colour-degenerate type
bins rather than defining symmetric errors around a central distance.
Because this calculation does not use $I_E-Y_E$, the underlying type
solutions need not agree with the random-forest SpT entries. We use these
distance ranges for comparison with the host distances; they do not enter
$P_{\rm bound}$.

C16, C20, C26, and C40 have $P_{\rm bound}>0.9$ and are priority targets
for spectroscopic follow-up. C43 has the smallest projected separation in
Table~\ref{tab:photometric}, 212~au, with $P_{\rm bound}=0.732$. The full
RGB atlas is presented in Appendix~\ref{app:photometric_atlas}.

% generated by build_candidate_tables.py; do not edit by hand
% requires \usepackage{multirow}
\begin{table*}[p]
\scriptsize
\setlength{\tabcolsep}{1.5pt}
\renewcommand{\arraystretch}{1.1}
\caption{Photometric candidates without usable spectra. Two rows per system as in Table~\ref{tab:spectroscopic}.}
\label{tab:photometric}
{\centering
\begin{tabular}{llrrrrrlrrrrp{2.2cm}}
\hline\hline
ID & Name & RA & Dec & $\mu_\alpha$ & $\mu_\delta$ & $d$ & SpT & sep & $s$ & $n_{\rm com}$ & $P_{\rm bound}$ & Notes \\
 & & (deg) & (deg) & (mas\,yr$^{-1}$) & (mas\,yr$^{-1}$) & (pc) & & ($^{\prime\prime}$) & (au) & & & \\
\hline
\multirow{2}{*}{C13} & WD J002759.23-632713.37 & 6.996819 & -63.453716 & 17.7$\pm$0.3 & -3.2$\pm$0.3 & 309$\pm$21 & WD & \multirow{2}{*}{9.42} & \multirow{2}{*}{2905} & \multirow{2}{*}{1.12} & \multirow{2}{*}{0.719} &  \\
 & J002800.49-632717.7 & 7.002081 & -63.454939 & 3.8$\pm$13.1 & -7.8$\pm$13.1 & 120--954 & M9 & & & & & VHS; \raisebox{3pt}{\fontsize{5}{6}\selectfont a} \\
\hline
\multirow{2}{*}{C14} & WD J060107.50-502027.05 & 90.281252 & -50.340849 & 32.6$\pm$0.1 & 12.1$\pm$0.1 & 97$\pm$1 & DA & \multirow{2}{*}{27.47} & \multirow{2}{*}{2675} & \multirow{2}{*}{0.08} & \multirow{2}{*}{0.006} &  \\
 & J060110.23-502036.1 & 90.292628 & -50.343364 & 27.8$\pm$77.7 & 8.4$\pm$84.8 & 163--1288 & M9--L0 & & & & & CatWISE; \raisebox{3pt}{\fontsize{5}{6}\selectfont a} \\
\hline
\multirow{2}{*}{C15} & WD J060624.70-313619.66 & 91.602949 & -31.605461 & 4.7$\pm$0.1 & 4.9$\pm$0.1 & 174$\pm$3 & DB & \multirow{2}{*}{8.74} & \multirow{2}{*}{1523} & \multirow{2}{*}{0.68} & \multirow{2}{*}{0.831} &  \\
 & J060625.31-313615.4 & 91.605476 & -31.604305 & 6.4$\pm$18.7 & 17.5$\pm$18.7 & 126--996 & M8--L0 & & & & & VHS \\
\hline
\multirow{2}{*}{C16} & WD J041443.71-185610.41 & 63.682152 & -18.936225 & 26.1$\pm$1.3 & 12.5$\pm$1.2 & 298$\pm$54 & WD & \multirow{2}{*}{6.14} & \multirow{2}{*}{1829} & \multirow{2}{*}{1.52} & \multirow{2}{*}{0.976} &  \\
 & J041443.38-185606.6 & 63.680773 & -18.935169 & 164.9$\pm$102.1 & -57.7$\pm$103.4 & 84--669 & M8--M9 & & & & & CatWISE \\
\hline
\multirow{2}{*}{C17} & WD J060118.10-351726.36 & 90.325420 & -35.290657 & 231.2$\pm$0.2 & 42.7$\pm$0.2 & 76$\pm$1 & WD & \multirow{2}{*}{7.02} & \multirow{2}{*}{537} & \multirow{2}{*}{--} & \multirow{2}{*}{$<0.001$} &  \\
 & J060118.11-351719.2 & 90.325465 & -35.288671 & -- & -- & 208--1648 & L0--L1 & & & & &  \\
\hline
\multirow{2}{*}{C18} & WD J055125.36-433215.76 & 87.855700 & -43.537712 & 88.5$\pm$0.6 & 73.3$\pm$0.8 & 116$\pm$5 & WD & \multirow{2}{*}{4.27} & \multirow{2}{*}{496} & \multirow{2}{*}{--} & \multirow{2}{*}{0.025} &  \\
 & J055125.65-433211.7 & 87.856883 & -43.536593 & -- & -- & 167--1326 & M9 & & & & & \raisebox{3pt}{\fontsize{5}{6}\selectfont a} \\
\hline
\multirow{2}{*}{C19} & WD J054910.07-501715.38 & 87.291975 & -50.287607 & 14.4$\pm$0.7 & -9.3$\pm$0.8 & 381$\pm$62 & WD & \multirow{2}{*}{3.02} & \multirow{2}{*}{1152} & \multirow{2}{*}{--} & \multirow{2}{*}{0.358} &  \\
 & J054910.25-501718.0 & 87.292713 & -50.288340 & -- & -- & 238--1885 & M8--M9 & & & & & \raisebox{3pt}{\fontsize{5}{6}\selectfont a} \\
\hline
\multirow{2}{*}{C20} & WD J054637.47-343924.58 & 86.656155 & -34.656830 & -17.4$\pm$0.1 & 3.3$\pm$0.2 & 317$\pm$9 & DB & \multirow{2}{*}{3.12} & \multirow{2}{*}{989} & \multirow{2}{*}{--} & \multirow{2}{*}{0.941} &  \\
 & J054637.71-343925.3 & 86.657133 & -34.657042 & -- & -- & 143--1132 & M9 & & & & &  \\
\hline
\multirow{2}{*}{C21} & WD J053307.50-353512.53 & 83.281277 & -35.586815 & 8.1$\pm$0.7 & -17.5$\pm$0.8 & 313$\pm$43 & WD & \multirow{2}{*}{5.47} & \multirow{2}{*}{1713} & \multirow{2}{*}{--} & \multirow{2}{*}{0.606} &  \\
 & J053307.91-353510.2 & 83.282981 & -35.586192 & -- & -- & 160--1269 & M9--L0 & & & & & \raisebox{3pt}{\fontsize{5}{6}\selectfont a} \\
\hline
\multirow{2}{*}{C22} & WD J053140.37-603027.91 & 82.918243 & -60.507753 & 3.4$\pm$0.5 & 16.6$\pm$0.6 & 340$\pm$31 & WD & \multirow{2}{*}{6.74} & \multirow{2}{*}{2293} & \multirow{2}{*}{--} & \multirow{2}{*}{0.596} &  \\
 & J053139.55-603024.9 & 82.914817 & -60.506922 & -- & -- & 216--1713 & M9--L1 & & & & &  \\
\hline
\multirow{2}{*}{C23} & WD J051451.93-533234.20 & 78.716413 & -53.542835 & 12.3$\pm$0.6 & 13.4$\pm$0.7 & 432$\pm$72 & WD & \multirow{2}{*}{3.36} & \multirow{2}{*}{1452} & \multirow{2}{*}{--} & \multirow{2}{*}{0.865} &  \\
 & J051452.30-533232.9 & 78.717927 & -53.542488 & -- & -- & 138--1094 & M8--M9 & & & & &  \\
\hline
\multirow{2}{*}{C24} & WD J051420.23-451103.47 & 78.584299 & -45.184298 & -6.2$\pm$0.4 & 10.1$\pm$0.5 & 462$\pm$55 & WD & \multirow{2}{*}{5.60} & \multirow{2}{*}{2583} & \multirow{2}{*}{--} & \multirow{2}{*}{0.662} &  \\
 & J051420.71-451101.2 & 78.586321 & -45.183688 & -- & -- & 219--1735 & M9--L0 & & & & &  \\
\hline
\multirow{2}{*}{C25} & WD J051053.78-371802.56 & 77.724098 & -37.300712 & 57.1$\pm$0.1 & -9.9$\pm$0.1 & 150$\pm$1 & DA & \multirow{2}{*}{10.41} & \multirow{2}{*}{1563} & \multirow{2}{*}{--} & \multirow{2}{*}{0.010} &  \\
 & J051053.30-371754.1 & 77.722113 & -37.298379 & -- & -- & 250--1982 & L0--L6 & & & & &  \\
\hline
\multirow{2}{*}{C26} & WD J051044.33-362126.49 & 77.684745 & -36.357359 & 53.6$\pm$0.1 & -84.8$\pm$0.1 & 90$\pm$1 & WD & \multirow{2}{*}{7.38} & \multirow{2}{*}{664} & \multirow{2}{*}{--} & \multirow{2}{*}{0.972} &  \\
 & J051044.97-362126.8 & 77.687411 & -36.357448 & -- & -- & 112--269 & L0--L1 & & & & &  \\
\hline
\multirow{2}{*}{C27} & WD J044637.00-225138.89 & 71.654206 & -22.860805 & 39.5$\pm$0.1 & -2.7$\pm$0.1 & 165$\pm$1 & DA & \multirow{2}{*}{7.36} & \multirow{2}{*}{1212} & \multirow{2}{*}{--} & \multirow{2}{*}{0.674} &  \\
 & J044637.02-225146.2 & 71.654254 & -22.862854 & -- & -- & 172--1364 & M9--L0 & & & & &  \\
\hline
\multirow{2}{*}{C28} & WD J043739.62-421451.17 & 69.415114 & -42.247548 & -62.3$\pm$0.5 & -85.4$\pm$0.7 & 143$\pm$5 & WD & \multirow{2}{*}{3.18} & \multirow{2}{*}{454} & \multirow{2}{*}{--} & \multirow{2}{*}{0.888} &  \\
 & J043739.75-421449.1 & 69.415662 & -42.246991 & -- & -- & 189--1499 & M9--L0 & & & & & \raisebox{3pt}{\fontsize{5}{6}\selectfont a} \\
\hline
\multirow{2}{*}{C29} & WD J041726.47-233302.72 & 64.360298 & -23.550757 & -1.2$\pm$0.3 & 1.2$\pm$0.3 & 343$\pm$24 & WD & \multirow{2}{*}{7.34} & \multirow{2}{*}{2518} & \multirow{2}{*}{--} & \multirow{2}{*}{0.874} &  \\
 & J041726.87-233257.9 & 64.361983 & -23.549427 & -- & -- & 81--642 & M8--M9 & & & & &  \\
\hline
\multirow{2}{*}{C30} & WD J041137.20-542744.66 & 62.905003 & -54.462406 & 35.0$\pm$1.0 & 54.1$\pm$1.0 & 252$\pm$35 & WD & \multirow{2}{*}{11.89} & \multirow{2}{*}{2997} & \multirow{2}{*}{--} & \multirow{2}{*}{0.279} &  \\
 & J041135.91-542741.2 & 62.899626 & -54.461464 & -- & -- & 180--259 & M8--L0 & & & & &  \\
\hline
\multirow{2}{*}{C31} & WD J040657.03-493121.22 & 61.737627 & -49.522563 & 223.3$\pm$0.1 & 253.3$\pm$0.1 & 61.6$\pm$0.2 & DA & \multirow{2}{*}{22.72} & \multirow{2}{*}{1400} & \multirow{2}{*}{--} & \multirow{2}{*}{$<0.001$} &  \\
 & J040656.21-493058.7 & 61.734228 & -49.516331 & -- & -- & 157--1243 & M8--M9 & & & & & \raisebox{3pt}{\fontsize{5}{6}\selectfont a} \\
\hline
\multirow{2}{*}{C32} & WD J040649.45-473016.63 & 61.706080 & -47.504620 & -2.0$\pm$0.5 & -23.0$\pm$0.7 & 226$\pm$18 & WD & \multirow{2}{*}{7.57} & \multirow{2}{*}{1708} & \multirow{2}{*}{--} & \multirow{2}{*}{0.293} &  \\
 & J040649.36-473009.2 & 61.705679 & -47.502582 & -- & -- & 245--1944 & M9--L0 & & & & &  \\
\hline
\multirow{2}{*}{C33} & WD J040129.92-502828.55 & 60.374688 & -50.474598 & 39.1$\pm$0.8 & 21.3$\pm$0.8 & 174$\pm$15 & WD & \multirow{2}{*}{8.04} & \multirow{2}{*}{1398} & \multirow{2}{*}{--} & \multirow{2}{*}{0.680} &  \\
 & J040130.38-502821.4 & 60.376584 & -50.472629 & -- & -- & 158--1250 & M9--L0 & & & & & \raisebox{3pt}{\fontsize{5}{6}\selectfont a} \\
\hline
\multirow{2}{*}{C34} & WD J040020.39-593444.26 & 60.084979 & -59.578962 & 73.9$\pm$0.2 & 1.7$\pm$0.2 & 80$\pm$1 & DA & \multirow{2}{*}{27.44} & \multirow{2}{*}{2199} & \multirow{2}{*}{--} & \multirow{2}{*}{0.365} &  \\
 & J040017.10-593454.4 & 60.071281 & -59.581783 & -- & -- & 101--797 & M8--M9 & & & & & \raisebox{3pt}{\fontsize{5}{6}\selectfont a} \\
\hline
\multirow{2}{*}{C35} & WD J033609.17-630413.74 & 54.038214 & -63.070485 & 7.1$\pm$0.7 & 3.3$\pm$0.7 & 210$\pm$15 & WD & \multirow{2}{*}{10.48} & \multirow{2}{*}{2196} & \multirow{2}{*}{--} & \multirow{2}{*}{0.353} &  \\
 & J033610.70-630415.4 & 54.044588 & -63.070944 & -- & -- & 175--1389 & M9--L0 & & & & &  \\
\hline
\multirow{2}{*}{C36} & WD J033458.69-545706.79 & 53.744548 & -54.951886 & 7.0$\pm$0.5 & 0.2$\pm$0.7 & 250$\pm$22 & WD & \multirow{2}{*}{8.75} & \multirow{2}{*}{2185} & \multirow{2}{*}{--} & \multirow{2}{*}{0.041} &  \\
 & J033457.76-545710.2 & 53.740694 & -54.952860 & -- & -- & 114--903 & M8--M9 & & & & & \raisebox{3pt}{\fontsize{5}{6}\selectfont a} \\
\hline
\multirow{2}{*}{C37} & WD J033056.54-453424.05 & 52.735587 & -45.573347 & 10.7$\pm$0.3 & 52.0$\pm$0.4 & 178$\pm$5 & WD & \multirow{2}{*}{7.06} & \multirow{2}{*}{1255} & \multirow{2}{*}{--} & \multirow{2}{*}{0.734} &  \\
 & J033056.11-453418.3 & 52.733794 & -45.571755 & -- & -- & 109--861 & M8 & & & & &  \\
\hline
\multirow{2}{*}{C38} & WD J031752.32-441050.72 & 49.468018 & -44.180757 & -2.6$\pm$0.2 & -31.4$\pm$0.3 & 181$\pm$5 & DC & \multirow{2}{*}{13.54} & \multirow{2}{*}{2446} & \multirow{2}{*}{--} & \multirow{2}{*}{0.196} &  \\
 & J031753.58-441051.5 & 49.473250 & -44.180989 & -- & -- & 206--1636 & M9--L0 & & & & &  \\
\hline
\multirow{2}{*}{C39} & WD J024528.95-492454.65 & 41.370643 & -49.415181 & 35.0$\pm$0.1 & 27.8$\pm$0.1 & 183$\pm$2 & DA & \multirow{2}{*}{14.28} & \multirow{2}{*}{2607} & \multirow{2}{*}{--} & \multirow{2}{*}{0.224} &  \\
 & J024528.08-492505.7 & 41.367039 & -49.418274 & -- & -- & 157--1241 & M9 & & & & & \raisebox{3pt}{\fontsize{5}{6}\selectfont a} \\
\hline
\multirow{2}{*}{C40} & WD J023937.95-380515.10 & 39.908137 & -38.087529 & 78.9$\pm$0.3 & 39.5$\pm$0.4 & 162$\pm$7 & WD & \multirow{2}{*}{5.97} & \multirow{2}{*}{969} & \multirow{2}{*}{--} & \multirow{2}{*}{0.920} &  \\
 & J023937.71-380509.9 & 39.907139 & -38.086089 & -- & -- & 134--1058 & T1 & & & & & \raisebox{3pt}{\fontsize{5}{6}\selectfont a} \\
\hline
\multirow{2}{*}{C41} & WD J022650.72-561020.47 & 36.711335 & -56.172353 & -3.7$\pm$0.2 & 10.4$\pm$0.2 & 177$\pm$3 & DA & \multirow{2}{*}{11.78} & \multirow{2}{*}{2086} & \multirow{2}{*}{--} & \multirow{2}{*}{0.358} &  \\
 & J022650.13-561031.1 & 36.708891 & -56.175312 & -- & -- & 151--1193 & M9--L0 & & & & &  \\
\hline
\multirow{2}{*}{C42} & WD J015039.62-563137.29 & 27.665115 & -56.527028 & -31.8$\pm$0.1 & -33.8$\pm$0.1 & 265$\pm$7 & DB & \multirow{2}{*}{4.43} & \multirow{2}{*}{1172} & \multirow{2}{*}{--} & \multirow{2}{*}{0.686} &  \\
 & J015039.47-563141.8 & 27.664476 & -56.528293 & -- & -- & 214--1693 & M9--L0 & & & & &  \\
\hline
\multirow{2}{*}{C43} & WD J002945.52-623223.64 & 7.439704 & -62.539902 & 241.4$\pm$0.5 & -190.9$\pm$0.4 & 81$\pm$2 & WD & \multirow{2}{*}{2.62} & \multirow{2}{*}{212} & \multirow{2}{*}{--} & \multirow{2}{*}{0.732} &  \\
 & J002946.10-623226.4 & 7.442097 & -62.540692 & -- & -- & 138--199 & L0--L2 & & & & &  \\
\hline
\multirow{2}{*}{C44} & WD J091759.33+635358.46 & 139.497217 & 63.899573 & -8.3$\pm$0.1 & -14.7$\pm$0.1 & 332$\pm$13 & DA & \multirow{2}{*}{7.57} & \multirow{2}{*}{2518} & \multirow{2}{*}{--} & \multirow{2}{*}{0.857} &  \\
 & J091758.31+635354.6 & 139.492997 & 63.898522 & -- & -- & 98--778 & M9--L0 & & & & & \raisebox{3pt}{\fontsize{5}{6}\selectfont a} \\
\hline
\multirow{2}{*}{C45} & WD J153239.37+771318.17 & 233.164073 & 77.221716 & -1.7$\pm$0.2 & -28.2$\pm$0.2 & 530$\pm$35 & DA & \multirow{2}{*}{4.03} & \multirow{2}{*}{2139} & \multirow{2}{*}{--} & \multirow{2}{*}{0.676} &  \\
 & J153239.37+771321.9 & 233.164061 & 77.222776 & -- & -- & 151--1200 & M8--M9 & & & & &  \\
\hline
\multirow{2}{*}{C46} & WD J183614.58+600553.52 & 279.060766 & 60.098200 & -25.1$\pm$0.3 & 4.1$\pm$0.3 & 147$\pm$3 & DA & \multirow{2}{*}{15.75} & \multirow{2}{*}{2321} & \multirow{2}{*}{--} & \multirow{2}{*}{0.111} &  \\
 & J183614.41+600537.8 & 279.060056 & 60.093844 & -- & -- & 175--1389 & M8--M9 & & & & & \raisebox{3pt}{\fontsize{5}{6}\selectfont a} \\
\hline
\end{tabular}
\par}
\vspace{2pt}
\begin{flushleft}
\footnotesize
\raisebox{3pt}{\fontsize{5}{6}\selectfont a} NISP-S \texttt{spe\_class}=galaxy; see Sect.~\ref{sec:photometric}.\\
Host SpT is from the literature, primarily \citet{Vincent2024}; C14 and C31 follow \citet{jim2023}, and WD denotes no literature subtype. Proper-motion sources and $n_{\rm com}$ are defined as in Table~\ref{tab:spectroscopic}. $P_{\rm bound}$ is the membership score before visual curation defined in Sect.~\ref{sec:membership}. All systems are retained after the image assessment and listed for reference.
\end{flushleft}
\end{table*}

\subsection{Membership scores}
\label{sec:membership}
We used a forward simulation to estimate an empirical-Bayes membership
score before visual curation, $P_{\rm bound}$, for each candidate. Mock companions were assigned
distances drawn from the host-distance distribution. Their colours and
absolute magnitudes were sampled from empirical UCD relations
\citep{Zerjal2026,Dominguez2026,Dupuy2012}, and their projected
separations from a wide-binary model \citep{Tian2020}. Contaminants were
resampled from the observed MER neighbour population and placed randomly
within the search regions. Both populations were passed through the same
photometric, morphological, and signal-to-noise criteria, yielding 20,321
mock companions and 6,252 mock contaminants for the likelihood calculation.

For each candidate, we combined the membership and chance-alignment hypotheses
through
\begin{align}
  P_{\rm bound} &= \frac{O}{1+O},\\
  O &= O_0\,\Lambda_{\rm phot}\Lambda_{IY}\Lambda_{\rm morph}
  \Lambda_{\rm dist}R_{\rm sep}C_{\rm comov}C_{\rm spec}.
\end{align}
Here $O$ is the membership-to-chance odds ratio, and $O_0$ is the prior odds.
The term $\Lambda_{\rm phot}$ compares $(Y_E-J_E,J_E-H_E,M_J)$ with the
companion model and $(Y_E-J_E,J_E-H_E,J_E)$ with the contaminant model,
where $M_J$ is evaluated at the host distance. Finite $I_E-Y_E$ colours
contribute the additional one-dimensional likelihood ratio $\Lambda_{IY}$.
$\Lambda_{\rm morph}$ is evaluated in the $\mu$--$\epsilon$ plane using
the point-source and extended-source reference populations. The
separation term is
\begin{equation}
  R_{\rm sep}=\left[\frac{\max(s,1\,{\rm au})}{1000\,{\rm au}}
  \right]^{-(\alpha+1)},
\end{equation}
where $s$ is the projected separation and $\alpha=1.6$ is the slope of
the wide-binary model \citep{Tian2020}. The factor $C_{\rm comov}$ takes
values of 50, 2, 0.25, and 1 for strong own-motion detections,
PM-consistent associations with weaker motion, proper-motion-rejected,
and unmeasured cases, respectively. $C_{\rm spec}$ was assigned from our
template-fit classifications: 3 for a reliable stellar fit, 0.02 for a
galaxy fit or a poor fit likely to be galactic, and 1 for weak or
unavailable spectra.

For spectroscopic systems, we compared the spectrophotometric distance
$d_{\rm sp}$ with the host distance $d_{\rm host}$ using
\begin{align}
  \ell &= \log_{10}\left(\frac{d_{\rm sp}}{d_{\rm host}}\right),\\
  \Lambda_{\rm dist} &= (1-w)\frac{\mathcal{N}(\ell;0,\sigma_\ell)}
  {0.5\ {\rm dex}^{-1}} + w .
\end{align}
Here $\mathcal{N}(\ell;0,\sigma_\ell)$ is a Gaussian probability density
in $\ell$, and the factor $0.5\ {\rm dex}^{-1}$ is the adopted broad
reference density for the chance-alignment hypothesis. The Gaussian term
measures agreement between the two distances, while the constant component,
with weight $w$, accommodates outliers. Centring the Gaussian at zero corresponds to no
common zero-point offset between the spectrophotometric and host distances.
Assuming a uniform prior on $w\in[0,0.5]$, the nine systems in the
associated spectroscopic sample (C01--C09; seven with strong own-motion
detections and two with weaker but consistent motion) give a posterior
mean of $w=0.146$ and a 95 per cent upper limit of 0.39. Eight systems satisfy $|\ell|<2\sigma_\ell$, while the ninth lies at
$2.1\sigma_\ell$. The dispersion $\sigma_\ell$ includes the
absolute-magnitude, spectral-subtype, and host-distance uncertainties.
The mean offset is $\overline{\ell}=+0.124$ dex, equivalent to 0.62 mag
in distance modulus, with eight of the nine values positive. Possible
contributors to the residual offset include subtype-dependent absolute
magnitudes and aperture or flux-calibration effects. The spectral types were assigned independently
of the host distances, and the distance term serves as a consistency
indicator within the membership score.
When no spectrophotometric distance is available, or when the spectral
fit is galactic or likely galactic, $\Lambda_{\rm dist}=1$. The same assignment is used for
Table~\ref{tab:photometric}, whose colour-derived distances are presented
independently of $P_{\rm bound}$.

We estimated chance alignments from the surface density of the outer-tail
control population, $\Sigma_{\rm field}=472.8\ {\rm deg}^{-2}$. For a search
annulus with inner and outer radii $\theta_{\rm in}$ and $\theta_{\rm out}$
in arcseconds, the expected number of chance alignments was
$\lambda=\Sigma_{\rm field}\pi[(\theta_{\rm out}/3600)^2-
(\theta_{\rm in}/3600)^2]$.
The 109 records with $s>2500$ au within the 560-record candidate sample
formed the control population, covering 0.2306 deg$^2$; the full search
area was 0.7960 deg$^2$.
Scaling this surface density to the full search area predicts
approximately 376 contaminants, leaving an excess of about 184 pair
records. We adopted this excess as $N_{\rm target}=184\pm36$, where the
uncertainty is the Poisson statistical error. Using $s_0=1500$ or 2000~au
to define the outer tail gives total excesses of 146 or 147 pair records,
quantifying the sensitivity to the adopted boundary. Genuine wide
companions contribute increasingly to the control population at smaller
separations. We calibrated the prior odds $O_0$ so that
$\sum_iP_i\simeq184$ over all 560 pair records,
where $P_i$ is the membership score of the $i$th record, obtaining
$O_0\simeq14.2$. At this calibration, 180 of the 560 pair records have
$P_{\rm bound}>0.5$. Changing the normalisation target from 150 to 220
changed the number above this threshold from 139 to 229.

The outer-tail records entered the same astrometric and image-classification
workflow as the inner records. This workflow produced the 46 systems in
Tables~\ref{tab:spectroscopic} and \ref{tab:photometric} and excluded 514
pair records, comprising 88 proper-motion rejections and 426
image-inspection rejections. The machine-readable screening list records
the exclusion category for each of these records. Using the search-distance
convention of the 109-record control sample, the excess before visual
curation separates into $18\pm9$ retained systems, $2\pm15$
proper-motion-rejected records, and $164\pm28$ image-rejected records.
Most of this excess therefore resides in the image-rejected class. The quoted diagnostic
uncertainties include Poisson fluctuations in both the inner and outer
counts.

For the retained systems, we evaluated the same diagnostic using the DR4
separations in Tables~\ref{tab:spectroscopic} and \ref{tab:photometric} and
the corresponding search areas. At $s_0=2500$ au, eight systems lie in the
outer tail and 38 in the inner region, giving an inner-region excess of
$18\pm9$ systems ($2.0\sigma$). For the 34 photometric candidates, the
corresponding excess is $10\pm8$ ($1.2\sigma$). Using $s_0=2000$ au gives
excesses of $14\pm6$ and $6\pm5$, respectively. The presence of genuine
wide companions in the outer tail, notably C08, makes these values
conservative estimates of the retained-sample excess. The summed scores of
the 46 retained systems, $\sum_iP_i=29.3$, are numerically consistent with
the $18\pm9$ estimate within its uncertainty.

We estimated $P_{\rm err}$, the density-estimation uncertainty in
$P_{\rm bound}$, by bootstrap resampling of the mock populations and
rebuilding the kernel density estimates (KDEs) at fixed $O_0$. Individual
scores rank membership support and guide follow-up priorities, and we use
the 0.5 threshold for sample diagnostics. The KDE bandwidth choice
contributes an additional source of systematic variation.

For a restricted discrimination check, we excluded the proper-motion,
spectral-classification, and spectral-distance factors and used a
magnitude-limited $J_E<21$ subset containing the same nine systems and
14 proper-motion-rejected systems. For the model using photometry,
morphology, and separation, the area under the curve (AUC) of the receiver
operating characteristic curve was 0.857, with a 95 per cent interval of
0.683--0.984, compared with 0.683 for $J_E$ alone. The paired AUC difference was $+0.175$, with a
95 per cent interval of $-0.056$--$+0.429$; 92 per cent of bootstrap
realisations were positive, so the improvement over brightness alone is
suggestive. This check characterises discrimination within the explicitly
classified subset and complements the control-area calibration of the full
candidate sample. As an internal diagnostic, randomising the separations
reduced the fraction of candidates with $P_{\rm bound}>0.5$ from 0.321 to
0.214.

%\FloatBarrier

%======================================================================
\section{Physical properties of the spectroscopic systems}
\label{sec:physical}

The 12 spectroscopic systems span spectral types M6--T6 and projected
separations of 263--2795~au. We analysed their WD hosts and companions
within a common age framework. The nine astrometrically associated systems
provide the primary physical sample; C01 and C09 carry weaker association
constraints, while the parameters of C10--C12 are conditional on their
candidate associations. The M-dwarf companions are included in the
colour--magnitude and individual-system analyses, while the evolutionary
mass inference covers the eight L/T companions.

\subsection{White dwarf parameters and ages}
\label{sec:wd_ages}

We derived the WD mass $M_{\rm WD}$, effective temperature $T_{\rm eff}$,
surface gravity $\log g$, and cooling age $t_{\rm cool}$ from
extinction-corrected Gaia photometry and distances using
\texttt{WD\_models} \citep{Cheng2019, Cheng2024}. The fits interpolate the
\citet{Bedard2020} cooling sequences and associated Montreal synthetic
photometry \citep{Bergeron2011}. We used Gaia DR4 photometry and the DR4
inverse-parallax distances described in Sect.~\ref{sec:data}, together
with Planck-based $E(B-V)$ values and an $R_V=3.1$ extinction law. For
each of 5000 Monte Carlo (MC) realisations of $(G_{\rm BP}-G_{\rm RP})_0$ and
$M_{G,0}$, we fitted hydrogen- and helium-atmosphere models separately
and evaluated the total age as
\begin{equation}
  t_{\rm total}=t_{\rm cool}+t_{\rm MS}(M_{\rm WD}),
\end{equation}
where $t_{\rm MS}$ is the progenitor main-sequence lifetime implied by the
initial--final mass relation (IFMR). The \texttt{WD\_models} total ages use
the \citet{Cummings2018} IFMR and non-rotating, solar-metallicity MIST
progenitor lifetimes \citep{Choi2016}.

We also computed Bayesian total-age posteriors with \textsc{wdwarfdate}
\citep{Kiman2022}, using the same cooling sequences, IFMR, and MIST
progenitor-lifetime models, together with a Salpeter initial mass function
and a constant star-formation-history prior. Both CMD and BDD total ages
comprise the cooling age and the progenitor main-sequence lifetime, but
differ in their model implementations and priors. For the five hosts with
secure DA classifications (C05, C07, C08, C09, and C12), the BDD posterior
provides the adopted total age for the subsequent companion analysis, while
the CMD result is retained for comparison. For C11, classified as DA: by
\citet{Vincent2024}, we retained both atmosphere solutions and treated the
DA result as provisional. The DA classifications of C11 and C12 follow
\citet{Vincent2024}, while C10 (also GD~491) is listed as DA in SIMBAD
\citep{Mickaelian2008}.

For the unclassified hosts, we report both DA and non-DA solutions. C03,
C04, C06, and C10 have Gaia-photometric masses below the mass range for a
physical progenitor solution and have no adopted total age. C04 lies redward of the central
model grid, with 38.7 per cent of the MC realisations yielding valid DA
parameters. The Gaia photometry and astrometry of C10 are affected by
blending with a nearby red source. All quoted intervals are 16--84 per cent
ranges.

\begin{figure}[!ht]
\centering
\includegraphics[width=\columnwidth]{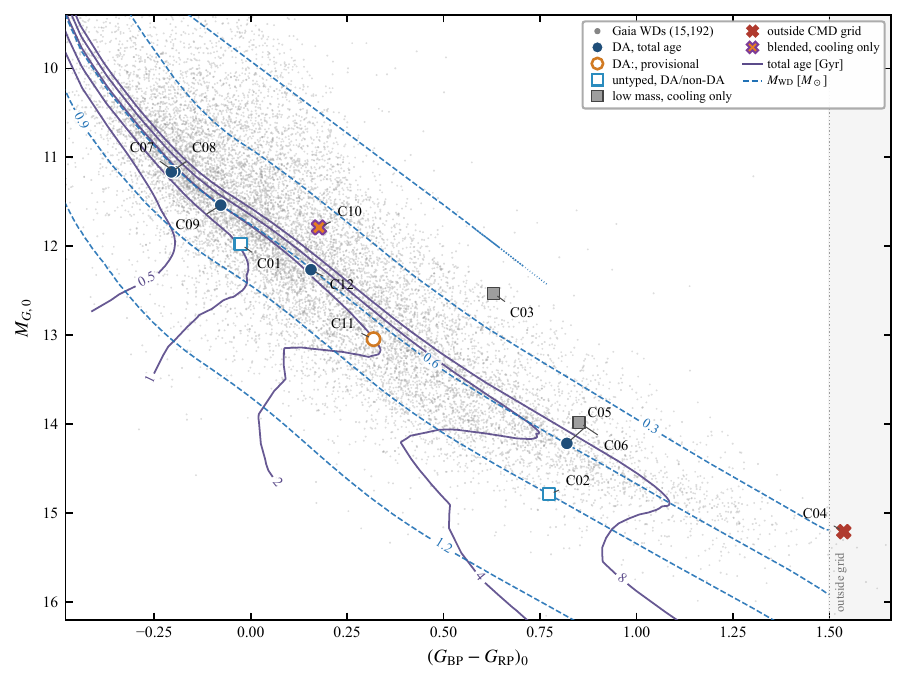}
\caption{Gaia CMD of the Euclid-selected WD sample and the 12 spectroscopic
hosts. Grey points show the 15,192 unique Gaia WDs in the DR1 sample.
Purple solid contours are total-age isochrones at 0.5, 1, 2, 4, and 8~Gyr
from the hydrogen-atmosphere models of \citet{Bedard2020}; blue dashed
curves are cooling tracks at 0.3, 0.6, 0.9, and 1.2~$M_\odot$. Marker
styles distinguish adopted DA ages, the provisional DA: host C11,
unclassified atmospheres, low-mass hosts with conditional cooling ages,
C04 outside the model grid, and the blended C10/GD~491 system. The shaded
region lies outside the model colour grid.}
\label{fig:wd_physical_cmd}
\end{figure}

Table~\ref{tab:wd_parameters} lists the resulting parameters and ages. The
five hosts with secure DA classifications have adopted BDD total ages of
2.42--6.69~Gyr and masses of 0.598--0.636~$M_\odot$. For C11, the
provisional DA and non-DA total ages are $3.02^{+4.74}_{-0.89}$ and
$4.13^{+5.62}_{-1.62}$~Gyr, respectively. The CMD total ages are lower than
the BDD values by factors of 1.5--2.3, primarily reflecting the different
progenitor-lifetime implementations and priors. Both sets are retained in
Table~\ref{tab:wd_parameters}. The conditional cooling ages span
0.15--5.32~Gyr.

Figure~\ref{fig:wd_physical_cmd} shows the hosts on the extinction-corrected
Gaia CMD, together with cooling tracks and total-age isochrones. Different
symbols mark the adopted DA ages, the provisional DA: host C11, and the
atmosphere-, grid-, or blending-dependent cases.

%\FloatBarrier
% generated by wd_ages/scripts/build_parameter_tables.py
\begin{table*}[p]
\scriptsize
\setlength{\tabcolsep}{1.5pt}
\renewcommand{\arraystretch}{1.3}
\caption{Parameters of the white dwarf hosts in the 12 spectroscopic systems. Cooling and CMD total ages are from \texttt{WD\_models}; BDD total ages are from \textsc{wdwarfdate}. For unclassified hosts, H/DA and He/non-DA values are given as `H/He'. Dashes mark unavailable quantities, and uncertainties denote 16--84 per cent intervals.}
\label{tab:wd_parameters}
{\centering
\begin{tabular}{lllrrrrrrp{1.8cm}}
\hline\hline
ID & Comp. & WD type & $M_{\rm WD}$ & $T_{\rm eff}$ & $\log g$ & $t_{\rm cool}$ & $t_{\rm tot,CMD}$ & $t_{\rm tot,BDD}$ & Notes \\
 & & & [$M_\odot$] & [K] & [cgs] & [Gyr] & [Gyr] & [Gyr] & \\
\hline
C01 & M7 & unclassified & $0.732/0.667$ & $12171/12029$ & $8.204/8.134$ & $0.49/0.48$ & $1.05/1.42$ & -- & -- \\
C02 & M8 & unclassified & $0.894/0.794$ & $5897/5652$ & $8.471/8.344$ & $5.08/4.82$ & $5.75/6.25$ & -- & -- \\
C03 & M9 & unclassified & $0.231/0.204$ & $6861/7107$ & $7.138/7.116$ & $0.81/0.88$ & -- & -- & $^{b}$ \\
C04 & L0 & unclassified & $0.384/0.319$ & $4207/4055$ & $7.644/7.498$ & $5.32/4.19$ & -- & -- & $^{c}$ \\
C05 & L1 & DA & $0.598^{+0.042}_{-0.041}$ & $5757^{+117}_{-108}$ & $8.018^{+0.067}_{-0.068}$ & $2.72^{+0.34}_{-0.18}$ & $4.48^{+1.51}_{-0.23}$ & $6.69^{+4.27}_{-1.87}$ & -- \\
C06 & L2 & unclassified & $0.458/0.359$ & $5638/5392$ & $7.767/7.592$ & $1.99/2.20$ & -- & -- & $^{b}$ \\
C07 & L2 & DA & $0.619^{+0.043}_{-0.039}$ & $16369^{+882}_{-745}$ & $8.005^{+0.070}_{-0.066}$ & $0.15^{+0.01}_{-0.01}$ & $1.55^{+0.86}_{-0.42}$ & $3.63^{+5.14}_{-2.05}$ & -- \\
C08 & L3 & DA & $0.636^{+0.017}_{-0.016}$ & $16741^{+371}_{-337}$ & $8.033^{+0.028}_{-0.026}$ & $0.149^{+0.004}_{-0.004}$ & $1.41^{+0.12}_{-0.20}$ & $2.42^{+3.27}_{-0.93}$ & -- \\
C09 & M6 & DA & $0.599^{+0.074}_{-0.067}$ & $13097^{+1282}_{-1155}$ & $7.986^{+0.120}_{-0.117}$ & $0.30^{+0.04}_{-0.04}$ & $2.01^{+4.01}_{-0.87}$ & $4.38^{+5.56}_{-2.59}$ & -- \\
C10 & T6 & DA & $0.393$ & $9481$ & $7.595$ & $0.45$ & -- & -- & $^{f}$ \\
C11 & L1 & DA: & $0.695^{+0.096}_{-0.093}$ & $8313^{+547}_{-483}$ & $8.160^{+0.146}_{-0.147}$ & $1.28^{+0.12}_{-0.10}$ & $2.00^{+0.86}_{-0.21}$ & $3.02^{+4.74}_{-0.89}$ & $^{g}$ \\
C12 & L8 & DA & $0.605^{+0.077}_{-0.076}$ & $9781^{+528}_{-482}$ & $8.010^{+0.124}_{-0.132}$ & $0.68^{+0.05}_{-0.05}$ & $2.27^{+4.57}_{-0.77}$ & $4.40^{+5.65}_{-2.32}$ & -- \\
\hline
\end{tabular}
\par}
\vspace{2pt}
\begin{flushleft}
\footnotesize
$^{b}$ Low-mass IFMR extrapolation gives non-physical total ages, so no
total age is adopted. Cooling ages are shown for both atmosphere branches.\\
$^{c}$ The H-branch parameters of C04 are derived from the valid MC
samples; its central colour has no \texttt{WD\_models} solution.\\
$^{f}$ The Gaia photometry and astrometry of C10 are affected by blending
with a nearby red source; formal uncertainties are omitted.\\
$^{g}$ The DA: classification of C11 makes its DA total age provisional.\\
CMD and BDD total ages reflect different IFMR, progenitor-lifetime,
and prior implementations.
\end{flushleft}
\end{table*}

\subsection{Companion properties}
\label{sec:companion_properties}

We examined the companions using their near-infrared colour--magnitude
positions and, for the L/T dwarfs, evolutionary models constrained by the
WD ages. The CMD comparison tests their consistency with the empirical UCD
sequence, while the evolutionary analysis provides the corresponding
physical parameters.

\begin{figure}[!ht]
\centering
\includegraphics[width=\columnwidth]{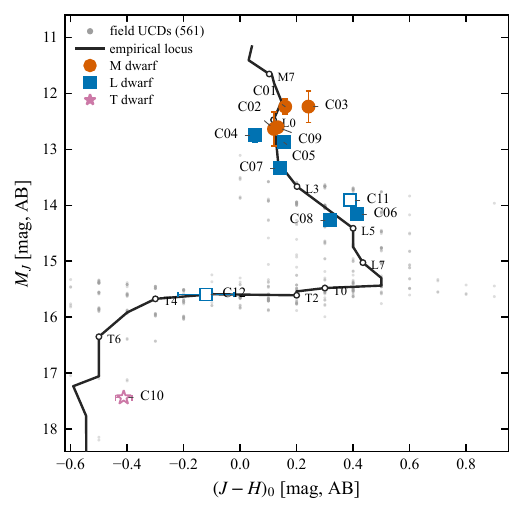}
\caption{Near-infrared CMD of the 12 spectroscopic companions. Orange
circles, blue squares, and the magenta star denote M, L, and T dwarfs.
Filled markers show the nine astrometrically associated systems and open markers show
C10--C12. Error bars include the host-distance uncertainties. Grey points
are 561 field UCDs from \citet{Dominguez2026}, and the black curve is the
empirical UCD sequence.}
\label{fig:companion_cmd}
\end{figure}

Figure~\ref{fig:companion_cmd} places the companions on the
extinction-corrected $(J-H)_0$--$M_J$ diagram, using the host distances and
propagating their uncertainties. The field-UCD sample of
\citet{Dominguez2026} provides the comparison population, shown as grey
points together with its empirical sequence. Filled markers denote the nine
associated systems and open markers the three candidates. The nine
astrometrically associated companions lie within
$2\sigma$ of the empirical UCD locus and follow the expected progression
from late-M through L types. C10--C12 are shown as open symbols because
their absolute magnitudes assume the candidate host distances. The CMD
provides an empirical comparison for the spectral classifications; the
source-specific offsets are discussed in
Sect.~\ref{sec:individual_systems}.

For low-mass stellar and substellar objects, temperature and age jointly
constrain the position on an evolutionary track. For the eight L/T companions,
we inferred physical parameters by combining the WD age posterior with an
effective-temperature prior derived from the Euclid spectral type. The temperature calibration follows
\citet{Kirkpatrick2021}. We used the solar-metallicity hybrid-grav Sonora
Diamondback evolutionary tracks of \citet{Morley2024} to find the mass
matching each sampled age and temperature, and evaluated $\log g$ and the
radius at the same mass and age. The sampling includes the intrinsic
scatter of the spectral-type--temperature relation. Subtype changes,
alternative WD ages, metallicity, and cloud prescriptions were evaluated
as separate systematic scenarios. The resulting masses are evolutionary-model
estimates at the assumed system age. For C04, C06,
and C10, which have no adopted WD total age, we instead present mass ranges
for assumed ages of 1--13~Gyr in Sect.~\ref{sec:individual_systems}.
Table~\ref{tab:companion_properties} lists the resulting parameters for
the eight L/T companions.

\begin{figure}[!ht]
\centering
\includegraphics[width=\columnwidth]{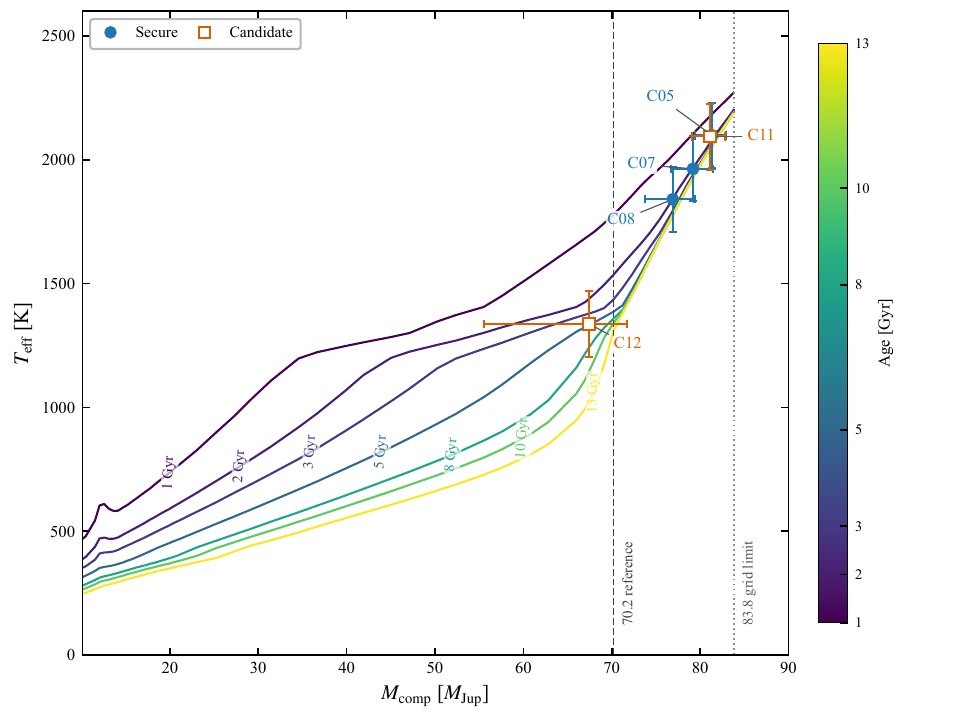}
\caption{Mass--temperature constraints from the Diamondback evolutionary
models for companions with adopted or provisional WD total ages. Coloured
curves are isochrones at 1, 2, 3, 5, 8, 10, and 13~Gyr. Filled circles
show the secure companions C05, C07, and C08; open squares show the
candidates C11 and C12. Error bars show 16--84\% intervals conditional on
grid-valid solutions. The dashed vertical line marks the
$70.2\,M_{\rm Jup}$ comparison reference, and the dotted line marks the
$83.8\,M_{\rm Jup}$ upper grid boundary. 
%The grid-bound fractions of C05 and C11 are quantified in Table~\ref{tab:companion_properties}.
}
\label{fig:companion_mass_models}
\end{figure}

Figure~\ref{fig:companion_mass_models} compares C05, C07, C08, C11, and C12
with the Diamondback isochrones. C05, C07, and C08 lie at the high-mass end
of the tracks, with C05 approaching the upper grid boundary. The broader
model range for C08 mainly reflects its spectral-subtype uncertainty. C11
and C12 are shown conditionally on their candidate associations. C11 lies
close to the upper grid boundary, while the interval for C12 extends across
the $70.2\,M_{\rm Jup}$ reference.

The $70.2\,M_{\rm Jup}$ reference is the hydrogen-burning minimum mass
(HBMM) of the solar-metallicity hybrid model \citep{Morley2024}. Since the
HBMM varies among evolutionary and atmosphere models, we also evaluated
the inferred masses using five alternative cloud/metallicity grids with
published HBMM values. Across these models, the probabilities that C05,
C07, and C08 exceed their respective HBMM span 0.006--1.000, indicating
that their stellar or substellar classifications depend on the adopted
model.

% generated by companion_properties/scripts/build_tables.py
\begin{table*}[p]
\scriptsize
\setlength{\tabcolsep}{4pt}
\renewcommand{\arraystretch}{1.3}
\caption{Physical parameters of the eight L/T companions in Table~\ref{tab:spectroscopic}. The listed intervals are 16--84 per cent ranges for grid-valid solutions.}
\label{tab:companion_properties}
{\centering
\begin{tabular}{llrrrrrr}
\hline\hline
ID & Comp. & $t_{\rm WD}$ & $T_{\rm eff}$ & $M_{\rm comp}$ & $\log g$ & $R_{\rm comp}$ & Notes \\
 & & [Gyr] & [K] & [$M_{\rm Jup}$] & [cgs] & [$R_{\rm Jup}$] & \\
\hline
C04 & L0 & -- & $2238$ & -- & -- & -- & $^{a}$ \\
C05 & L1 & $6.69^{+4.27}_{-1.87}$ & $2097$ & $81.3^{+1.6}_{-1.9}$ & $5.346^{+0.006}_{-0.006}$ & $0.95^{+0.02}_{-0.02}$ & $^{b}$ \\
C06 & L2 & -- & $1964$ & -- & -- & -- & $^{a}$ \\
C07 & L2 & $3.63^{+5.14}_{-2.05}$ & $1964$ & $79.2^{+2.3}_{-2.5}$ & $5.346^{+0.007}_{-0.010}$ & $0.94^{+0.02}_{-0.02}$ & -- \\
C08 & L3 & $2.42^{+3.27}_{-0.93}$ & $1839$ & $76.9^{+2.5}_{-3.1}$ & $5.347^{+0.008}_{-0.019}$ & $0.93^{+0.02}_{-0.01}$ & -- \\
C10 & T6 & -- & $966$ & -- & -- & -- & $^{a}$ \\
C11 & L1 & $3.02^{+4.74}_{-0.89}$ & $2097$ & $81.1^{+1.7}_{-2.1}$ & $5.344^{+0.005}_{-0.005}$ & $0.95^{+0.02}_{-0.02}$ & $^{b}$ \\
C12 & L8 & $4.40^{+5.65}_{-2.32}$ & $1336$ & $67.4^{+4.3}_{-11.9}$ & $5.351^{+0.037}_{-0.107}$ & $0.88^{+0.02}_{-0.06}$ & -- \\
\hline
\end{tabular}
\par}
\vspace{2pt}
\begin{flushleft}
\footnotesize
$^{a}$ No WD total age is adopted. \\
$^{b}$ For C05 and C11, 72 and 75 per cent of the nominal age--temperature
draws yield grid-valid solutions, respectively. Assigning the grid-bound
draws to the upper boundary gives median masses of 82.1 and
81.8~$M_{\rm Jup}$.
\end{flushleft}
\end{table*}

\subsection{Individual systems}
\label{sec:individual_systems}

\subsubsection{Published benchmarks: C04 and C05}
\label{sec:individual_benchmarks}

C04 corresponds to WDJ011001.84--592642.22 and its L2 companion in
\citet{Rothermich2024}. Propagating the companion's proper motion to a
common epoch gives a positional agreement of 0.33\arcsec\ with our Euclid
source, while the host proper motion and parallax are also consistent.
After masking the artefact-affected wavelength interval, the Euclid template
fit gives a marginal L0 classification, compared with the literature L2 type.

The host atmosphere is unclassified, so we retain both DA and non-DA
solutions and adopt no total age. For the valid hydrogen-atmosphere
solutions, the host mass is $0.384\,M_\odot$ and the conditional cooling age
is 5.32~Gyr. The mass interval includes the literature value of
$0.43\,M_\odot$, while the cooling-age interval encompasses the literature
lower limit of $>5.9^{+4.8}_{-3.0}$~Gyr. The companion mass is evaluated as
a function of assumed age: for the literature L2 type, assumed ages of
1--13~Gyr give companion masses of 75.4--79.8~$M_{\rm Jup}$. For the Euclid
L0 type, valid solutions extend only to younger ages before the inferred
masses exceed the model grid.

C05 is the WD~J0400$-$2611 system of \citet{Bravo2025}. Our host values,
$T_{\rm eff}=5757$~K and $\log g=8.018$, agree with the published values of
$5688\pm89$~K and $8.00\pm0.04$ within their respective uncertainties. The
adopted \textsc{wdwarfdate} age of $6.69^{+4.27}_{-1.87}$~Gyr agrees with
the literature value of $7.58^{+4.06}_{-2.41}$~Gyr within the uncertainties.
For the companion, the Euclid spectrum gives a marginal L1 fit, compared
with the literature classification of L0. The grid-valid age--temperature
samples give a companion mass of $81.3^{+1.6}_{-1.9}\,M_{\rm Jup}$. About
23 per cent of the nominal draws lie above the grid limit; assigning these
draws to the boundary gives a median mass of 82.1~$M_{\rm Jup}$.

\subsubsection{M-dwarf associations: C01, C02, C03, and C09}
\label{sec:individual_m_dwarfs}

The four M-dwarf companions follow the empirical near-infrared sequence.
C02 and C03 belong to the strong own-motion sample, while C01 and C09 have
consistent but weaker motion. C01, C02, and C03 have unclassified hosts, for
which both atmosphere branches are retained; no single total age is adopted
for these systems.

C09 has a DA host with an adopted total age of
$4.38^{+5.56}_{-2.59}$~Gyr. Its M6 companion lies on the warm side of the
UCD regime and is not part of the L/T evolutionary-mass analysis. These
systems extend the associated sample into the M-dwarf regime and provide a
warmer comparison with the L/T companions. 

\subsubsection{Strongly co-moving L-dwarf systems: C06, C07, and C08}
\label{sec:individual_l_dwarfs}

C06 shows the closest agreement with its host's proper motion in the sample
($n_{\rm com}=0.06$ over the 14.6-yr VHS--Euclid baseline) and has an L2
companion at 470~au. Since its unclassified host has no adopted total age,
we evaluated the companion mass over 1--13~Gyr, obtaining
75.4--79.8~$M_{\rm Jup}$. This narrow range reflects the weak age dependence
of the evolutionary models at this temperature.

C07 and C08 have hot DA hosts with adopted total ages of
$3.63^{+5.14}_{-2.05}$ and $2.42^{+3.27}_{-0.93}$~Gyr, respectively. Their
L2 and L3 companions have nominal masses of $79.2^{+2.3}_{-2.5}$ and
$76.9^{+2.5}_{-3.1}\,M_{\rm Jup}$. The evaluated age, subtype, and
evolutionary-model scenarios give 74.4--82.8~$M_{\rm Jup}$ for C07 (L1--L3)
and 67.6--82.7~$M_{\rm Jup}$ for C08 (L1--L5); the wider range for C08 is
dominated by its weak subtype constraint. At 2795~au, C08 is the widest strong co-moving
system in the sample. The companions in C06, C07, and C08 are also newly
identified L dwarfs with NISP-S spectral classifications.

\subsubsection{The T6 dwarf in GD 491: C10}
\label{sec:individual_t6}

C10 has a secure T6 spectral classification and a nominal projected
separation of 263~au at the host distance. Its membership score is
$P_{\rm bound}=0.943$. In the absence of a second astrometric epoch for
the companion, we discuss its distance-dependent properties conditional
on association with GD~491.

The host has a red Gaia neighbour at 0.87\arcsec, corresponding to
approximately 50~au at the same distance. Their parallaxes and proper
motions are consistent, and the small chance-alignment probability
supports a physical association. After subtracting the WD contribution
from the blended 2MASS and WISE photometry, the neighbour's infrared
SED is consistent with a late-M dwarf. At the Gaia DR4 host distance,
the empirical absolute-magnitude sequence gives a best solution of M7,
while the NIR-only template colours favour M8. The published scatter of
the absolute-magnitude relations leaves both subtypes viable, so we
describe the neighbour as an M7--M8 candidate pending spectroscopy.
The M7 empirical predictions are approximately 1.4--1.6~mag brighter
than the observed Gaia DR4 value of $G=18.72$; the corresponding offset
is smaller for M8, reflecting the sensitivity of the optical comparison
to the adopted subtype and absolute-magnitude calibration.
Blending with this neighbour affects the WD parameters, so no total
age is adopted for GD~491.

Transiting Exoplanet Survey Satellite
(TESS) observations add information on the central pair. \citet{Xing2024}
listed four flares for the red neighbour's TIC entry. These events are
consistent with the magnetic activity observed in mid- to late-M dwarfs
\citep{Gunther2020}. Given the unresolved TESS aperture, they trace magnetic
activity in the central pair.
GD~491 is a known DAV with multiperiodic pulsations
\citep{Bognar2024,Fu2019,Romero2022}, including the
298.89-s mode discovered by \citet{Romero2022}. Our 20-s SPOC light curves
\citep{Ricker2015} recover this mode at 298.894~s with phase coherence
across seven sectors. The best-fitting asteroseismic model of
\citet{Romero2022} gives $M_{\rm WD}=0.675\,M_\odot$,
$T_{\rm eff}=9890$~K, and $-\log(M_{\rm H}/M_\ast)=9.25$. The higher
seismic mass supports attributing the lower Gaia-photometric value in
Table~\ref{tab:wd_parameters} to the blended single-source fit and
provides an independent constraint on the WD interior.

The spectrophotometric distance of C10 is $111\pm10$~pc, compared with
the formal host distance of 56.2~pc. At the host distance, C10 lies
approximately 1.1~mag below the empirical T6 sequence in
Fig.~\ref{fig:companion_cmd}. Adopting the spectrophotometric distance
shifts it 1.5~mag brighter, placing it approximately 0.4~mag brighter
than that sequence. Its T6 classification corresponds to
$T_{\rm eff}\simeq966$~K, for which the hybrid-grav tracks give masses
of 27.3--66.4~$M_{\rm Jup}$ over an illustrative age range of
1--13~Gyr. A second astrometric epoch would test its association with
GD~491, while spatially resolved photometry and an independent host
distance would refine its luminosity and projected separation.

If both companions are confirmed, GD~491 would form a hierarchical triple
with a late-M candidate at approximately 50~au and a T6 dwarf at 263~au, both on
wide orbits. This would provide a distinctive counterpart to Wolf~1130,
in which the M subdwarf and WD form a close post-common-envelope binary
and the T8 companion occupies a wide orbit \citep{Mace2018}. The
combination of a T6 spectrum, a flare-active late-M candidate, and a known
DAV makes GD~491 a promising system for linking WD evolution, late-M magnetic
activity, and T-dwarf atmospheres within a common age framework.

\subsubsection{Candidate L-dwarf systems: C11 and C12}
\label{sec:individual_l_candidates}

C11 has a secure L1 spectrum and a membership score of
$P_{\rm bound}=0.996$. Its proper-motion measurement has large
uncertainties and is compatible with both the host motion
($n_{\rm com}=0.59$) and zero motion ($n_0=0.33$). Its host has a
provisional DA: classification and a total-age posterior of
$3.02^{+4.74}_{-0.89}$~Gyr. Under this age and the L1 temperature
prior, the companion has a nominal mass of
$81.1^{+1.7}_{-2.1}\,M_{\rm Jup}$. For approximately 22 per cent of
the age--temperature draws, the inferred mass lies above the upper grid
boundary; assigning these draws to the boundary gives a median mass of
81.8~$M_{\rm Jup}$. The non-DA host-age solution changes the inferred
mass by less than 0.2~$M_{\rm Jup}$.

C12 has a marginal L8 template fit, a membership score of
$P_{\rm bound}=0.835$, and no second-epoch proper-motion measurement.
Its nominal projected separation is 2148~au. The DA host has a total
age of $4.40^{+5.65}_{-2.32}$~Gyr. Conditional on association, this
age and the L8 temperature prior give a nominal companion mass of
$67.4^{+4.3}_{-11.9}\,M_{\rm Jup}$. The evaluated age, subtype
(L6--T0), and evolutionary-model scenarios expand the mass range to
48.1--74.8~$M_{\rm Jup}$. This range crosses the
$70.2\,M_{\rm Jup}$ reference; for the nominal L8 case, the
probability above this reference is 0.288.

%\FloatBarrier

%======================================================================
\section{Discussion}
\label{sec:discussion}

Our resolved-wide search extends the census of WD+UCD systems into a
distance regime that has been difficult to explore uniformly. The six
new UCD companions have WD hosts at distances of 127--368~pc, with a
median of 198~pc. The most distant new system is C03, which has an M9
companion and a WD host at $368\pm48$~pc. C07 is the most distant of the
new L-dwarf systems, with an L2 companion and a host distance of
$232\pm5$~pc. For comparison, the ten
WD--substellar systems reported by \citet{Casewell2026} have host
distances of 43.6--130.4~pc, with seven inside 100~pc. Euclid's deep
near-infrared imaging and high angular resolution thus extend resolved
companion searches well beyond the immediate solar neighbourhood. The
recovery of C04 and C05 provides an external check of the search and
multi-epoch association procedure \citep{Rothermich2024,Bravo2025}.

Euclid's depth also defines a strongly type-dependent discovery volume.
For the representative absolute magnitudes adopted in
Sect.~\ref{sec:selection}, the $J_{\lim}=24.11$ limit corresponds to
detection distances of approximately 840, 260, and 70~pc for L, T, and
Y dwarfs, respectively \citep{Dupuy2012}. This hierarchy is consistent
with the predominance of late-M and L companions in the current
associated sample and with the nearby T6 candidate C10, while also
illustrating the much smaller volume accessible for Y-dwarf companions.

Automated NISP-S classification also affects the completeness of UCD
searches. C03 carries a galaxy label, while our template fit gives an
M9 classification and its proper motion independently supports
association with the WD host. This case shows that compact, red UCDs
with cool-dwarf molecular features can be assigned galaxy labels.
Rejecting sources on this label alone would therefore remove genuine
companions, whereas spectral inspection and template fitting can recover
their cool-dwarf classifications. C10--C12 define the next confirmation
steps. C10 requires a second epoch to test its association and improved
deblending in the host field, C11 requires a more constraining
proper-motion measurement, and C12 requires both an additional epoch
and a firmer spectral classification. Together, they provide focused
targets for combined astrometric and spectroscopic follow-up.

At the sample level, later Euclid epochs will be especially valuable
for the faint and northern candidates that currently lack VHS or
CatWISE2020 measurements. New epochs can supply the proper motions
needed to test their association with the WD hosts, while targeted
near-infrared spectroscopy can refine companion classifications. The 34 photometric candidates beyond the spectroscopic
sample provide a concrete target set for this follow-up, with host
distances reaching 530~pc and broad classifications that are
predominantly M and L. Thirty lack second-epoch astrometry, while the
other four have weaker motion constraints. As these observations enlarge
the associated sample,
the forward selection model and sensitivity estimates can be developed
into a full selection function, enabling measurements of the
wide-companion separation distribution and occurrence rate. WD
chronology will then provide independent ages for atmospheric and
evolutionary modelling, establishing a broader set of coeval benchmarks.

%======================================================================
\section{Conclusions}
\label{sec:conclusions}

We have carried out a systematic search for spatially resolved, wide UCD
companions to Gaia WDs in Euclid DR1-Foundation. The neighbourhood sample
comprised 14,317 unique Gaia WDs with retained MER neighbours and yielded
560 UCD-candidate pair records. We present 12 spectroscopic systems and
34 additional photometric candidates, together with multi-epoch
astrometric measurements and NISP-S spectral classifications where
available. Forward simulations provide selection efficiencies and membership
scores before visual curation, with the chance-alignment normalisation
calibrated using the outer-separation control estimate.

Nine systems are astrometrically associated with their WD hosts: six
newly identified UCD companions, the published UCD benchmarks C04 and
C05, and the M6 dwarf C09. Seven have strong own-motion detections,
while the other two have weaker but host-consistent motion. The six new
UCDs have WD hosts at distances of 127--368~pc, with a median of
198~pc, and projected separations of 470--2795~au. C08, at 2795~au, is
the widest strong co-moving system in the sample.

The 12 spectroscopic systems span M6--T6, and the nine astrometrically
associated companions are consistent with the empirical near-infrared
colour--magnitude sequence at the $2\sigma$ level. The five hosts with
secure DA classifications have adopted total ages of 2.42--6.69~Gyr.
For C05, C07, and C08, the three co-moving L dwarfs with adopted host
ages, coeval Diamondback calculations give nominal masses of
approximately 77--81~$M_{\rm Jup}$. Their stellar or substellar
classifications vary among atmosphere and evolutionary models near the
hydrogen-burning boundary.

C10--C12 are retained as additional spectroscopic candidates. C10 has a
secure T6 spectral classification but lacks a second-epoch measurement.
Together with the late-M candidate neighbour, C10 makes GD~491 a potential
hierarchical triple with two wide low-mass companions. C11 has a secure
L1 spectrum with weak proper-motion constraints.
C12 has a marginal L8 template fit and also lacks a second epoch. C03
combines an M9 template classification and strong co-moving evidence
with an automated galaxy label, showing that rejection based on this
label alone can remove genuine compact cool companions.

Later Euclid epochs and targeted near-infrared spectroscopy will test
candidate membership and refine companion classifications. The enlarged
associated sample, combined with the forward selection model, can
support completeness calculations and subsequent measurements of the
wide-companion separation distribution and occurrence rate. WD
chronology can then supply independent ages for atmospheric and
evolutionary modelling, expanding the sample of coeval benchmarks.

%======================================================================
\begin{acknowledgements}
This work was supported by the National Natural Science Foundation of China under Grant No.~12503036 and the China Postdoctoral Science Foundation under grant No.~2024M760242.
H.T. is supported by the National Key R\&D Program of China No. 2025YFF0511002 and 2024YFA1611902 and the China Manned Space Project with grant No. CMS-CSST-2025-A11.
JNF acknowledges the support from the National Natural Science
Foundation of China (NSFC) through the grant 12427804,
and the China Manned Space Program with grant
no. CMS-CSST-2025-A13, the Tianchi Talent Introduction Plan, and
the Central Guidance for Local Science and Technology Development
Fund under No. ZYYD2025QY27. \\
This work has made use of the Euclid DR1 data from the {\it Euclid} mission of the European Space Agency (ESA), 2026, \url{https://doi.org/10.57780/esa-d079c51}.
This work has made use of data from the European Space Agency (ESA) mission
{\it Gaia} (\url{https://www.cosmos.esa.int/gaia}), processed by the {\it Gaia}
Data Processing and Analysis Consortium (DPAC,
\url{https://www.cosmos.esa.int/web/gaia/dpac/consortium}). Funding for the DPAC
has been provided by national institutions, in particular the institutions
participating in the {\it Gaia} Multilateral Agreement.
This paper uses data from the VISTA Hemisphere Survey, ESO programme ID 179.A-2010 (PI: McMahon).
This publication makes use of data products from the Wide-field Infrared Survey Explorer, which is a joint project of the University of California, Los Angeles, and the Jet Propulsion Laboratory/California Institute of Technology, funded by the National Aeronautics and Space Administration.

This research has made use of the SIMBAD database, operated at CDS, Strasbourg, France.

\end{acknowledgements}

%======================================================================

%======================================================================
\begin{appendix}

\nolinenumbers

\section{Photometric candidate atlas}
\label{app:photometric_atlas}
Figure~\ref{fig:photometric_atlas} shows the 34 photometric candidates
in the order of Table~\ref{tab:photometric}. 
C13--C16 have proper motions consistent with
their hosts but below the strong own-motion threshold, 
while C17--C46 were retained by the
photometric and image assessment. The panels follow this order from
left to right and top to bottom. Euclid source names and angular scale
bars are shown in the individual panels.
\begin{figure*}[!t]
\centering
\providecommand{\CandRGB}[1]{%
\includegraphics[width=0.225\textwidth]{#1}}
\begin{tabular*}{\textwidth}{@{\extracolsep{\fill}}cccc}
\CandRGB{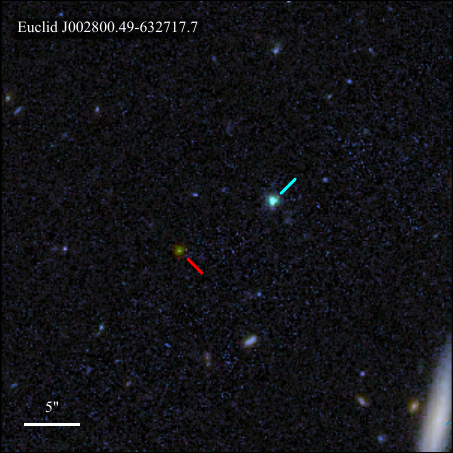} & \CandRGB{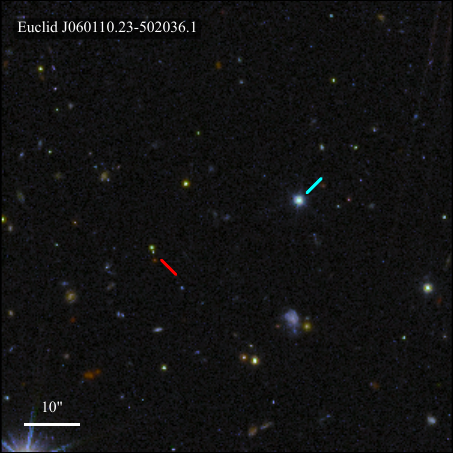} & \CandRGB{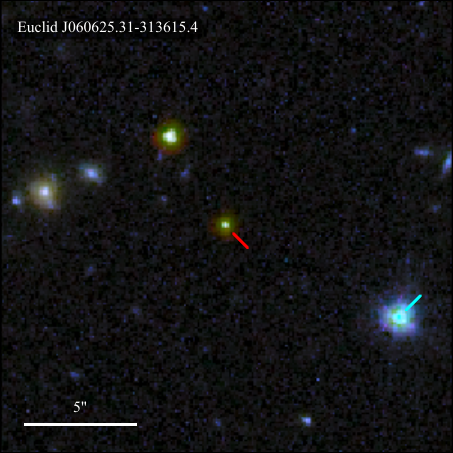} & \CandRGB{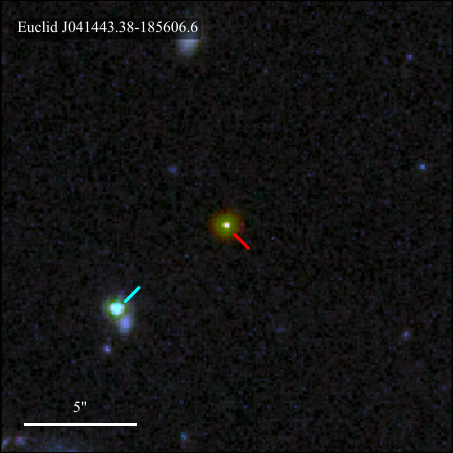} \\[3pt]
\CandRGB{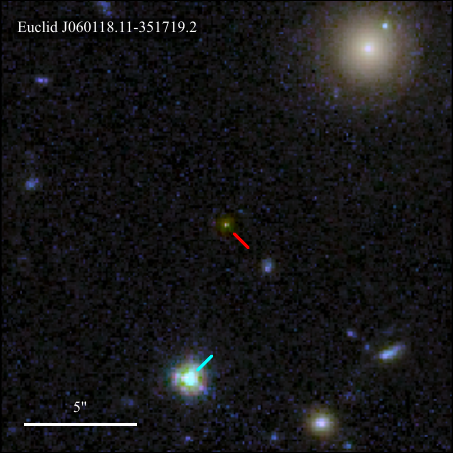} & \CandRGB{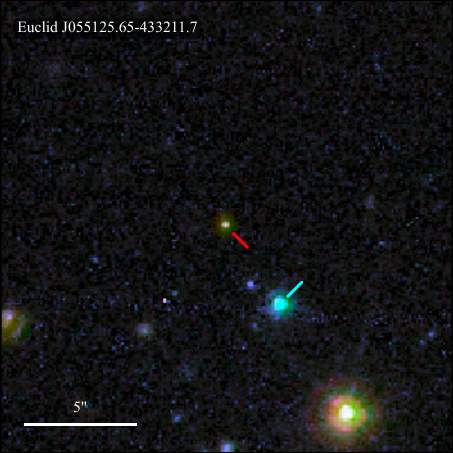} & \CandRGB{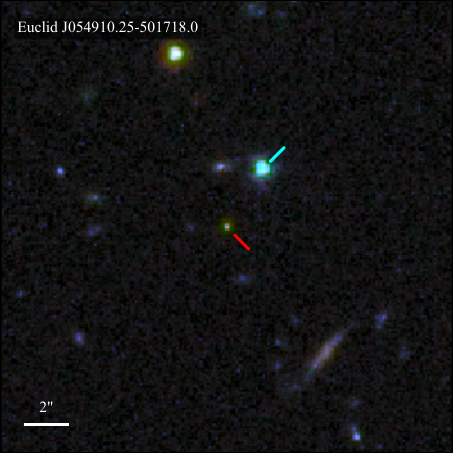} & \CandRGB{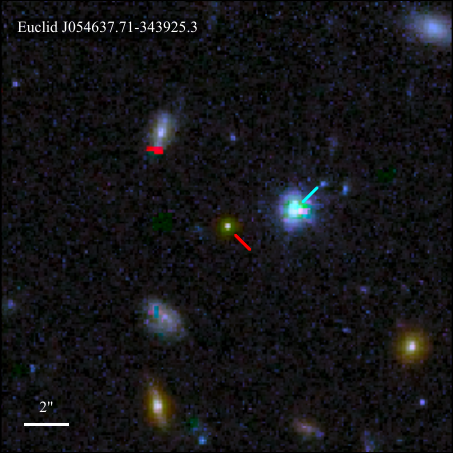} \\[3pt]
\CandRGB{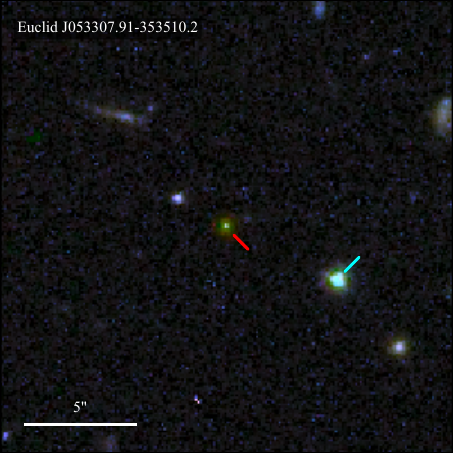} & \CandRGB{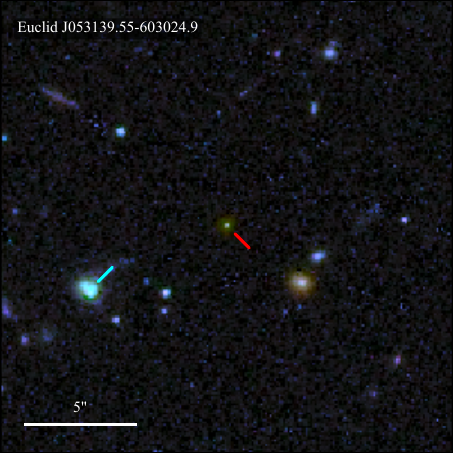} & \CandRGB{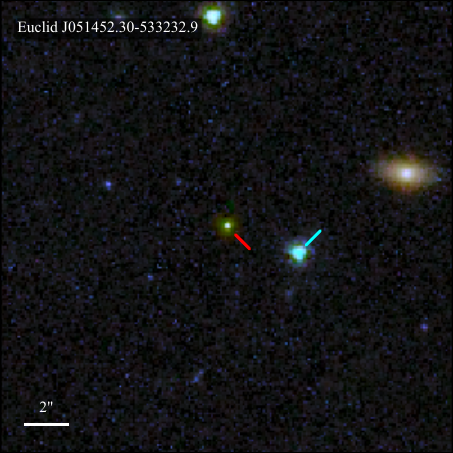} & \CandRGB{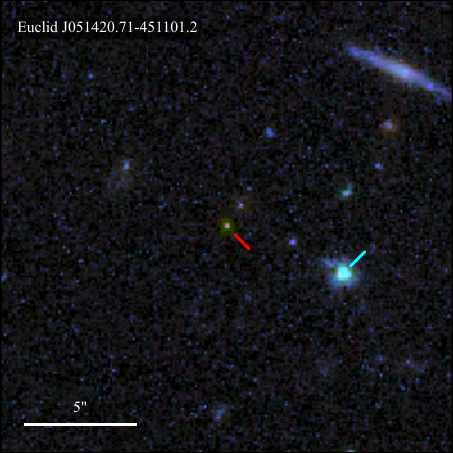} \\[3pt]
\CandRGB{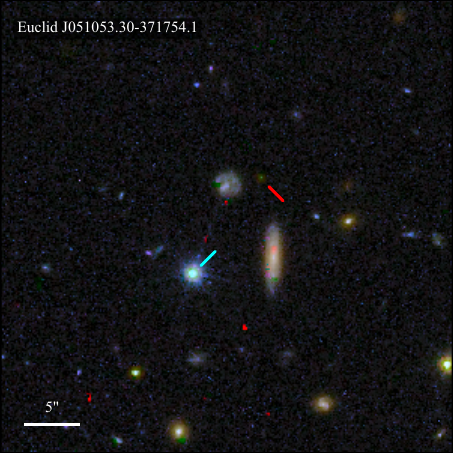} & \CandRGB{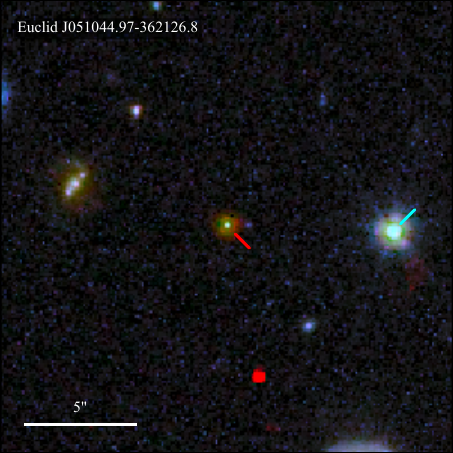} & \CandRGB{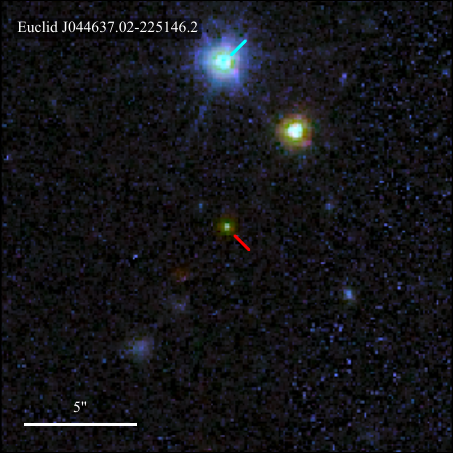} & \CandRGB{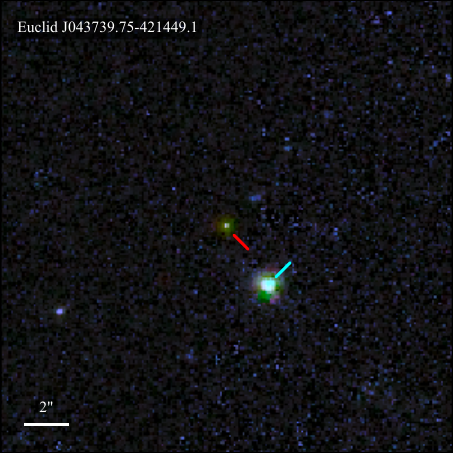} \\[3pt]
\CandRGB{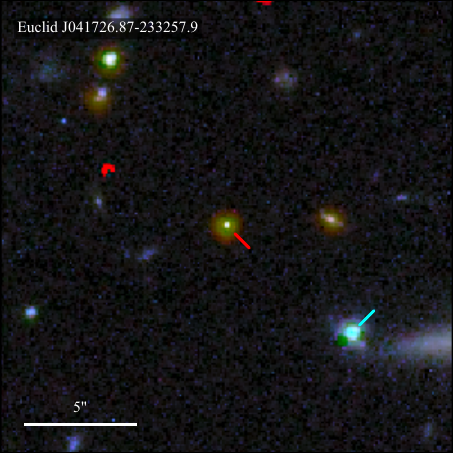} & \CandRGB{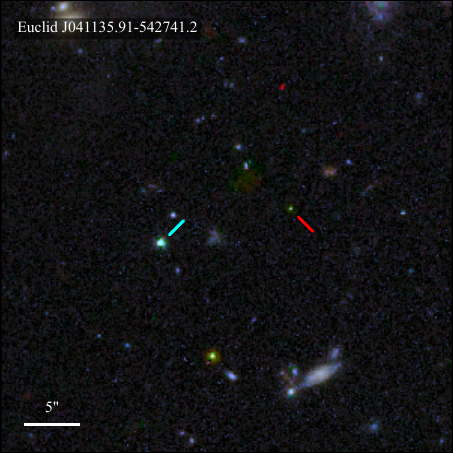} & \CandRGB{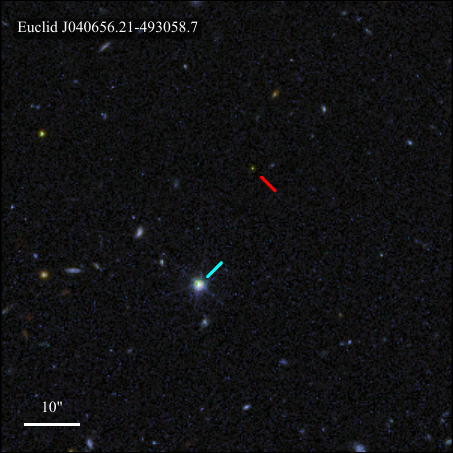} & \CandRGB{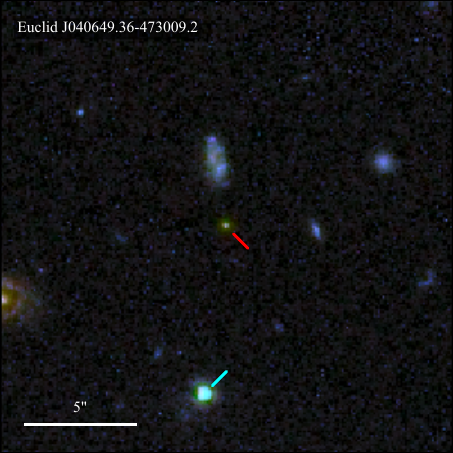} \\[3pt]
\end{tabular*}

\captcont{Euclid natural-colour cutouts of the photometric candidates. Panels are ordered C13--C32 from left to right and top to bottom. 
%The Eummy composites use $B=I_E$, $G=(Y_E+J_E)/2$, and $R=H_E$, with an $I_E$-dominated adaptive luminance channel. 
North is up and east is left. Cyan and red tick marks identify the WD and candidate, respectively. White scale bars indicate 2, 5, or 10 arcsec.}
\label{fig:photometric_atlas}
\end{figure*}

\begin{figure*}[p]
\centering
\providecommand{\CandRGB}[1]{%
\includegraphics[width=0.225\textwidth]{#1}}
\begin{tabular*}{\textwidth}{@{\extracolsep{\fill}}cccc}
\CandRGB{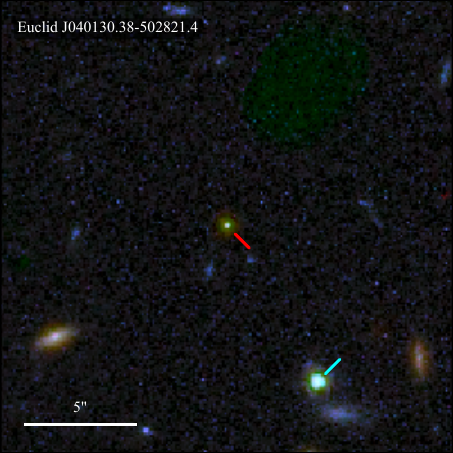} & \CandRGB{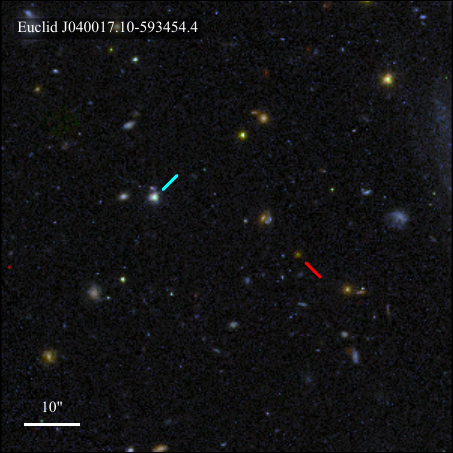} & \CandRGB{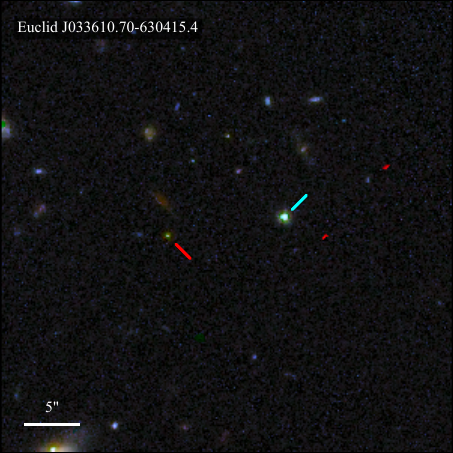} & \CandRGB{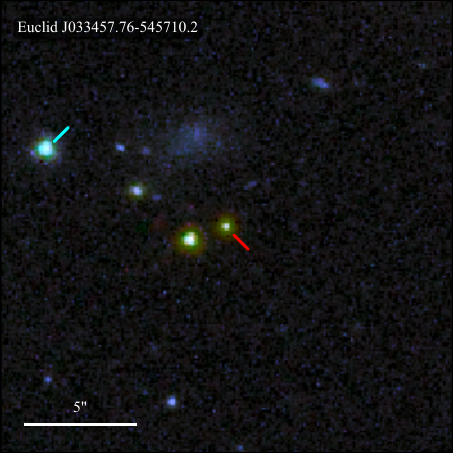} \\[3pt]
\CandRGB{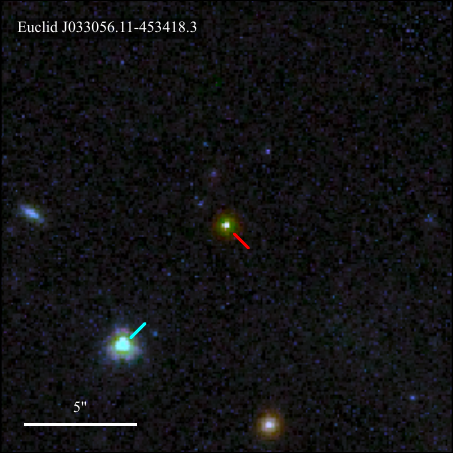} & \CandRGB{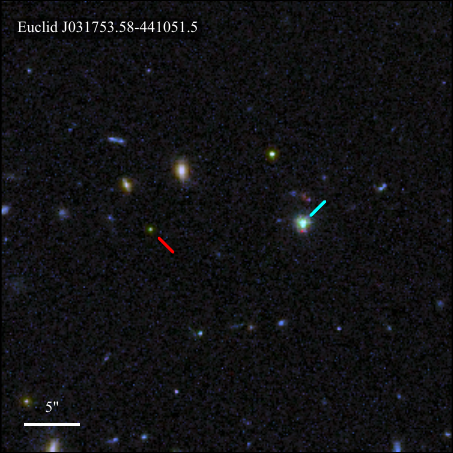} & \CandRGB{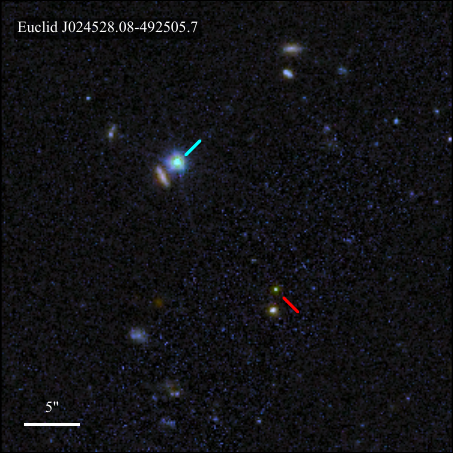} & \CandRGB{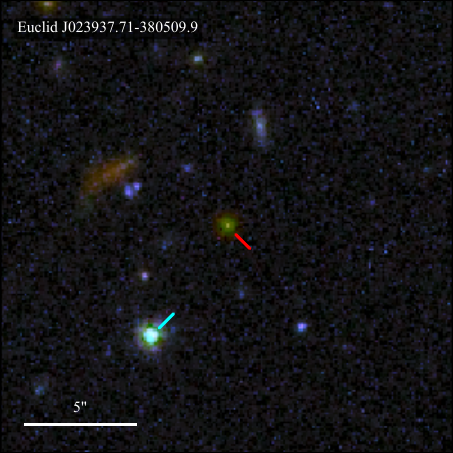} \\[3pt]
\CandRGB{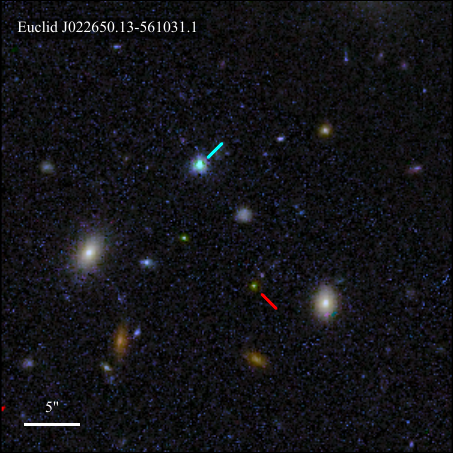} & \CandRGB{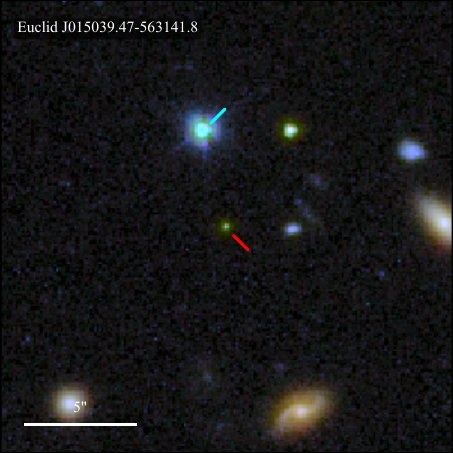} & \CandRGB{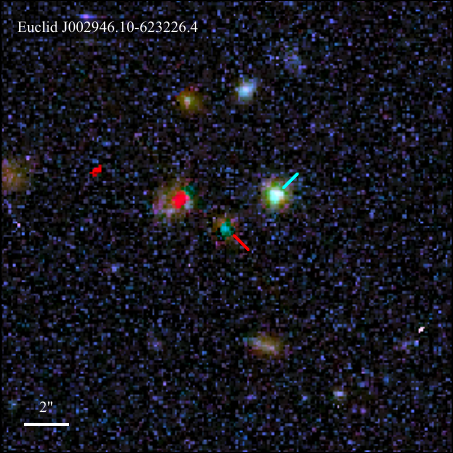} & \CandRGB{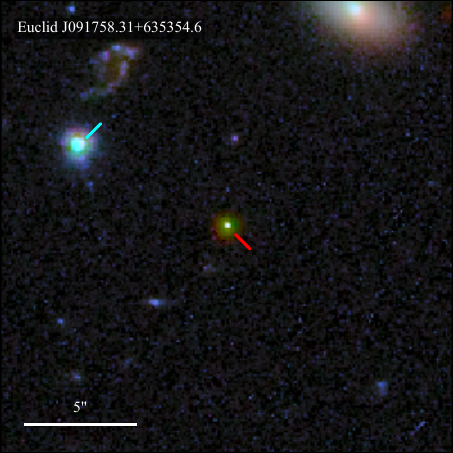} \\[3pt]
\CandRGB{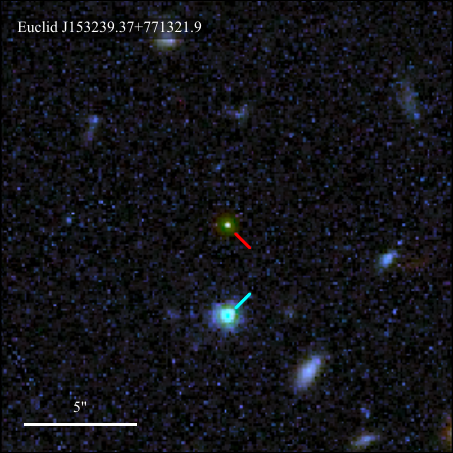} & \CandRGB{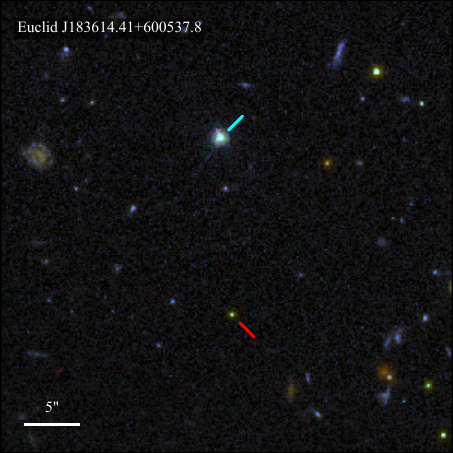} &  &  \\[3pt]
\end{tabular*}

\caption*{Continued. Panels are ordered C33--C46 from left to right and top to bottom.
%Euclid natural-colour cutouts of the photometric candidates. Panels are ordered C33--C46 from left to right and top to bottom. The Eummy composites use $B=I_E$, $G=(Y_E+J_E)/2$, and $R=H_E$, with an $I_E$-dominated adaptive luminance channel. North is up and east is left. Cyan and red tick marks identify the WD and candidate, respectively. White scale bars indicate 2, 5, or 10 arcsec. For C37, the empty $J_E$ input was replaced by $Y_E$.
}
\end{figure*}

\end{appendix}

\end{document}